%% file: main.tex
\documentclass[conference]{IEEEtran}

\IEEEoverridecommandlockouts
\usepackage{cite}
\usepackage{amsmath,amssymb,amsfonts}
\usepackage{algorithmic}
\usepackage{graphicx}
\usepackage{textcomp}
\usepackage{xcolor}
\def\BibTeX{{\rm B\kern-.05em{\sc i\kern-.025em b}\kern-.08em
    T\kern-.1667em\lower.7ex\hbox{E}\kern-.125emX}}
\usepackage[utf8]{inputenc} 
\usepackage[T1]{fontenc}    
\usepackage{hyperref}       
\usepackage{multirow}
\usepackage{url}            
\usepackage{booktabs}       
\usepackage{nicefrac}       
\usepackage{microtype}      
\usepackage{subcaption}
\usepackage{cancel}

\begin{document}
\title{Physics-Constrained Local Neural Operators with Gradient-Norm Task Balancing for Multi-Field Reconstruction of the Inner Solar Boundary State}

\author{
\IEEEauthorblockN{
Vignesh Kumar Pandian Sathia\IEEEauthorrefmark{1},
Reza Mansouri\IEEEauthorrefmark{1},
Sukirti Bhattarai\IEEEauthorrefmark{1},\\
Dustin J. Kempton\IEEEauthorrefmark{1},
Pete Riley\IEEEauthorrefmark{2},
Rafal A. Angryk\IEEEauthorrefmark{1}
}

\IEEEauthorblockA{
\IEEEauthorrefmark{1}\textit{Department of Computer Science, Georgia State University},
Atlanta, USA\\
\{spandian1, rmansouri1, sbhattarai6, dkempton1, rangryk\}@gsu.edu 
}

\IEEEauthorblockA{
\IEEEauthorrefmark{2}\textit{Predictive Sciences Inc.},
San Diego, USA\\
pete@predsci.com
}
}

\maketitle

\input{abstract}
\input{chapters/introduction}
\input{chapters/related_work}
\input{chapters/data_preparation}

\input{chapters/working}
\input{chapters/experiments}
\input{chapters/ablation}
\input{chapters/discussion}
\input{chapters/conclusion}

\section*{Acknowledgment}
This work used the PROFLEX-CI GPU computing resources at Georgia State University, which are supported by the U.S. National Science Foundation under Grant No. 2430193.

\bibliographystyle{ieeetr}
\bibliography{main}
\end{document}

%% file: abstract.tex
\begin{abstract}
The Solar wind is a continuous flow of charged particles emanating from the solar surface and governed by complex, interacting magnetohydrodynamic (MHD) processes. Accurate specification of inner-boundary conditions is essential for heliospheric modeling and solar wind prediction, and prior work has shown that Local Neural Operators (LocalNO) can reconstruct the full multi-field MHD state. However, training such multi-output operators poses two challenges that purely data-driven regression does not address: (1) the six target fields differ substantially in scale and learning difficulty, so a naively summed loss allows easier components to dominate optimization at the expense of harder ones, and (2) independently regressed thermodynamic fields are not guaranteed to remain physically consistent with one another. We address both within LocalNO, reconstructing
transverse velocity, transverse magnetic field, density, and temperature at
30 solar radii ($R_\odot$) from the radial velocity and radial magnetic field. First, we balance the task-specific heads with GradNorm adaptive loss
weighting. Second, we introduce an equation-of-state loss, formulated in log
space, that penalizes reconstructions that are individually accurate but
thermodynamically inconsistent. On a MAS-derived dataset, the resulting model achieves a median anomaly correlation coefficient above 0.99 for all six fields. GradNorm stabilizes physics-constrained training, improving density, temperature, and azimuthal magnetic field reconstruction relative to the constraint alone, and the constraint slightly improves the thermodynamic fields, density and temperature. We further show that GradNorm must operate on standardized rather than physical-unit losses: applied in CGS units, training collapses (PSNR 5.7\,dB versus 41.9\,dB).

\end{abstract}

%% file: chapters/introduction.tex
\section{Introduction}
\label{sec: introduction}

The solar wind is a stream of charged particles emanating from the solar corona and propagating through the inner heliosphere (up to 5 AU) and outer heliosphere toward the heliopause. Understanding and predicting the solar wind is a fundamental problem in space physics and heliophysics because it governs the transport of solar plasma and magnetic fields through the heliosphere, drives space weather disturbances, and directly impacts planetary magnetospheres, satellite operations, communication systems, and human space exploration.

In this work, we focus on the solar MHD state at 30 $R_\odot$, an inner boundary that is particularly relevant for heliospheric simulations.  We assume that two physically meaningful quantities are available on this spherical surface: radial velocity ($v_r$) and radial magnetic field ($\textbf{B}_r$). From these inputs, we seek to reconstruct transverse velocity ($v_\theta, v_\phi$), transverse magnetic field ($\mathbf{B}_\theta, \mathbf{B}_\phi$), density ($\rho$), and temperature ($T$) which are intrinsically governed by physical constraints and could be used to enforce consistency. Because MAS enforces zero tangential velocity exactly at $30 R_\odot$, we predict $v_\theta$ and $v_\phi$ at a neighboring shell ($30.74 R_\odot$) where they are non-trivial, while $\mathbf{B}_\theta, \mathbf{B}_\phi, \rho,$ and $T$ are reconstructed at $30 R_\odot$. This is a challenging task for several reasons. First, the target variables are strongly coupled through nonlinear physical structure. Second, the mapping is multi-field and high-dimensional, with each prediction corresponding to a structured field over the entire boundary surface rather than a single scalar. Third, the problem exhibits multi-scale spatial dependence.

Traditional supervised learning methods like Convolutional architectures may be sensitive to discretizations or resolution changes and may struggle to capture the spherical geometry and longitudinal wraparound effectively. Multilayer Perceptrons may be even more limited, since they are not translation invariant, and may even struggle to capture long-range interactions across the domain. More broadly, physical field reconstruction on a spherical boundary is not merely a pixel-to-pixel regression problem, it is an operator-learning problem in which the model must infer a functional transformation from partial boundary information as input to a complete multi-variable state as discussed in ~\ref{subsec:related_neural_operators}.

Neural operators provide a natural framework for this class of problems \cite{reza2025a, reza2025b}. Rather than learning a finite-dimensional mapping tied to a specific discretization, neural operators aim to approximate operators between infinite-dimensional function spaces. Among these methods, Local Neural Operators offer an appealing balance between expressive power and inductive bias. By emphasizing localized interactions while still learning function-space mappings, they are well suited for settings where the target variables depend on local structure but also emerge from broader physical coupling. For solar MHD state reconstruction, this locality-aware formulation can help exploit the spatial organization present on the spherical boundary without reducing the task to purely pointwise estimation.

This paper builds upon the work presented in \cite{vignesh2026localnostatereconstruction} and presents the problem of solar boundary-state reconstruction as a multi-output operator-learning problem and evaluates LocalNO for this task at 30 $R_\odot$ using multi-task learning framework. Our central premise is that radial velocity and radial magnetic field contain sufficient latent information to reconstruct the missing boundary fields. This problem is closely aligned with the way operational solar wind prediction systems are constructed, like in WSA/ENLIL \cite{arge2000, odstrcil2003modeling}, the near-Sun solar wind state is specified from available magnetic-field information and then supplied as an inner-boundary condition to a heliospheric MHD model. Beyond the immediate predictive task, this learned reconstruction can then serve as a complete boundary condition for downstream heliospheric models, providing a holistic surrogate modeling framework.

The contributions of this work are threefold. First, we formulate solar boundary reconstruction as a multi-task based operator learning problem, where two observed radial components are used to predict a six-channel magnetohydrodynamic target. Second, we focus on implementing GradNorm to stabilize the training of multi-scale data and an equation-of-state constraint derived in log space. Third, the ablation studies explore the effectiveness and feasibility of various components that best suit the current problem setting of spherical boundary reconstruction. While the present work focuses on learning the boundary mapping itself, it is intended as a foundation for future integration with full inner heliospheric simulation frameworks.

The rest of the paper is organized as follows. Section~\ref{sec: related_work} reviews prior work in solar wind prediction, scientific surrogate models, and neural operator methods. Section~\ref{sec: data_preparation} explores the data transformation and preprocessing steps needed to handle the multi-scale components. Section~\ref{sec: methodology} discusses the problem setting, model architecture and training configuration, Section ~\ref{sec:experiments} describes the various experimental setup, evaluation strategy, baseline architectures, and proposed model, Section~\ref{sec: ablation} presents ablation studies used to identify suitable configurations for the proposed reconstruction setting. Section ~\ref{sec: discussion} compares the results and their applicability in this study. To further the scientific research in this domain and share our findings, the code for presented work is available at \cite{sathia2026solarwindprediction}.

%% file: chapters/related_work.tex
\begin{figure*}
    \centering
    \includegraphics[width=\linewidth]{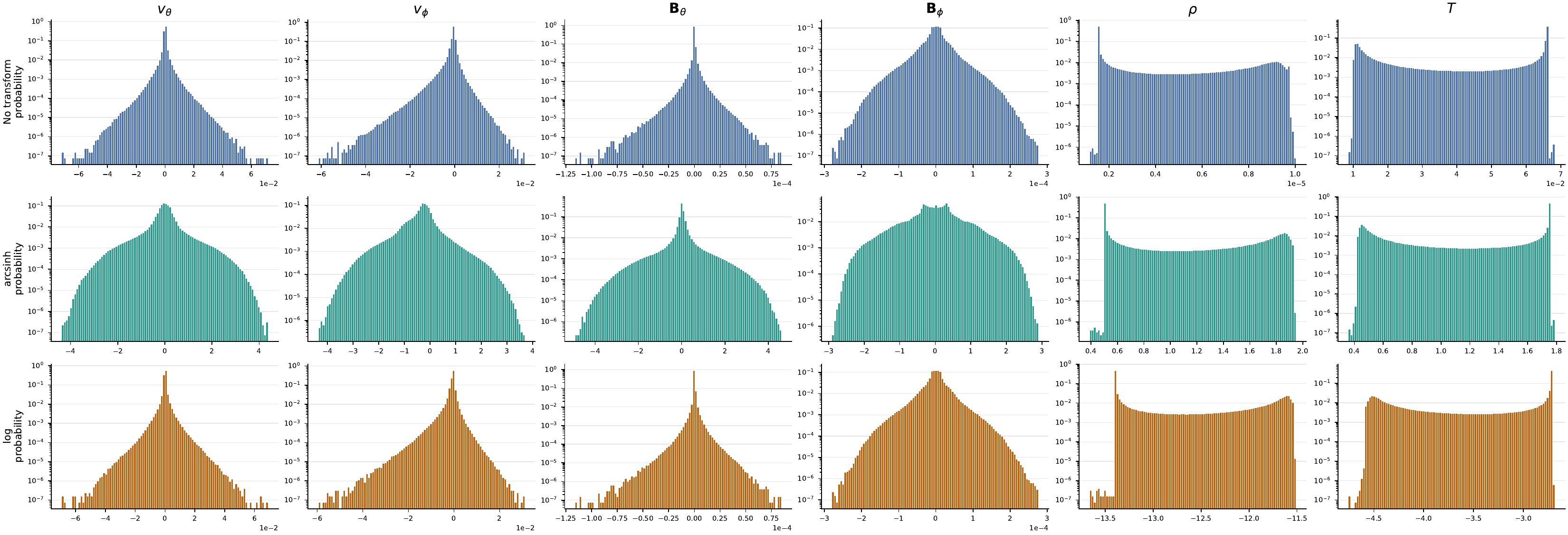}
    \caption{Data distribution. Top row represents the original data, Middle row represents the transformed data with $arcsinh$ transformation, and Bottom row represents $\log$ transformation for variables $v_\theta, v_\phi, \mathbf{B}_\theta, \mathbf{B}_\phi, \rho$, and $T$. We choose $arcsinh$ transformation for signed scalar fields and $\log$ transformation for positive scalar fields }
    \label{fig:data_distribution}
\end{figure*}

\section{Related Work}
\label{sec: related_work}

\subsection{Data-Driven Modeling in Solar and Space Physics}

Physical systems are modeled using two broad paradigms: simulations and inversions. Forward simulations deals with known or assumed physical governing laws and evolving the system forward through numerical solvers or partial differential equations. Models in this paradigm include ballistic extrapolation methods \cite{Schwenn1990, Neugebauer1998}, Arge-Pizzo kinematic models \cite{arge2000, arge2003}, HUX \cite{riley2021hux, riley2022hux}, MAS \cite{riley2001mas}, ENLIL \cite{enlil2023}, and other MHD-based heliospheric models. MAS stands for Magnetohydrodynamic Algorithm outside a Sphere and provides a physics based MHD model to simulate the solar corona by solving for the time-dependent resistive thermodynamic MHD equations in 3D spherical coordinates. It provides the training data used in this study because it contains the target variables described in Section ~\ref{sec: data_preparation}.

The latter paradigm, inversion, aims to infer guiding parameters of the system, from observed quantities. Inversion techniques have become quite useful for surrogate modeling and Machine learning has become increasingly important for inversion modeling of solar physics and space weather forecasting, where complex nonlinear dynamics, expensive numerical simulations, and limited direct observations motivate surrogate and hybrid modeling approaches. Inversion techniques like Physics-informed Neural Networks \cite{raissi2019physics,cuomo2022scientific, cai2021physics, shaier:pinn}, Physics-encoded Neural Networks \cite{rao:2021:penn1, guo:2024:penn2, qin:2023:penn3}, Physics-guided Neural Networks \cite{pawar_2021_pgml, robinson:2022:pgml2,faroughi:2023:pgml3}, deal with coordinate grids as inputs and predict target variables. Another framework for the problem setting is directly learning the reconstruction maps from input fields using approaches like CNN-based architectures in \cite{de629solardenoising, xu2020solar, reza2025dkist} used for solar image denoising using CNNs, Autoencoder-based approaches \cite{cinelli2021vae} and heliophysics foundation models such as Surya \cite{roy2025suryafoundationmodelheliophysics} provide additional examples of representation learning for solar data, and U-Net based architecture have also been used for detection and analysis of solar eruptive events \cite{stepenyuk2026segmentation} and \cite{reza2025dkist} maps granular structures through semantic segmentation for a potential avenue for linking solar dynamics to surrogate models.

Much of this literature focuses on forecasting one or a small number of scalar or field-valued observables from historical measurements or simulation outputs. In contrast, the present problem concerns reconstruction of an entire multi-field boundary state from only two observed components on a spherical surface. Our setting instead requires estimating missing physical variables that are distributed across the entire spherical boundary and are coupled through underlying hydrodynamic and magnetic structure. As a result, the task is closer to partial state reconstruction than conventional forecasting. This places it at the intersection of space physics, inverse problems, and structured scientific machine learning.

\subsection{Surrogate Modeling for Physical Systems}

Surrogate models have long been used to accelerate numerical simulation and approximate expensive forward models in physics. Early approaches relied on reduced-order models \cite{frangos2010surrogate, benner2015survey}, Gaussian processes \cite{gramacy2020surrogates}, or polynomial approximations. A major challenge in surrogate modeling for physical systems is preserving the physical and geometrical structure of the underlying problem. Many physical quantities are not independent; they arise from coupled governing equations and conservation constraints. As a result, purely black-box regression may achieve low average error while still producing physically inconsistent fields. For boundary reconstruction problems such as ours, this issue is especially relevant because the predicted variables are intended to serve as inputs to downstream inner-heliospheric models.

\subsection{Neural Operators}
\label{subsec:related_neural_operators}

Neural operators were introduced to learn mappings between function spaces rather than between fixed-length vectors. This formulation makes them well suited for parametric PDE problems, where the goal is to map an input field, coefficient, or boundary condition to a solution field.  Several neural operator architectures have been proposed in recent years. Among the most prominent are the Fourier Neural Operator (FNO) \cite{li2020fno, du2024glno}, which uses spectral convolution in Fourier space to capture global interactions efficiently, and variants that adapt this idea to different geometries and domains like Spherical Fourier Neural Operator (SFNO) \cite{bonev2023sfno}, Tensorized Fourier Neural Operator (TFNO) \cite{kossaifi2023tfno}, and Geometry-informed Neural Operators \cite{li2023gino}. These methods have demonstrated strong performance on a wide range of PDE benchmarks, including fluid flow, thermodynamic equations, and other spatiotemporal systems. Local Neural Operators (LocalNO) \cite{liu2024lno} was proposed to address some of these limitations by emphasizing localized kernel interactions using differential and integral kernels, while still retaining the operator learning perspective. Local operator formulations learn neighborhood-based interactions that can better capture fine-scale structure, sharp gradient regions, and localized correlations. This makes LocalNO a compelling candidate for solar boundary reconstruction.

\subsection{Loss Balancing in Multi-Task Learning}

Jointly predicting several output fields turns training into a multi-task
optimization problem, in which the per-task losses can differ by orders of
magnitude in scale and convergence rate, so that a uniformly weighted sum lets
the easiest tasks dominate the shared representation. Several strategies have
been proposed to address this imbalance. Kendall et al.~\cite{kendall2018multi}
weight each task loss by a learned homoscedastic uncertainty, while Dynamic
Weight Average~\cite{liu2019mtan} adjusts weights according to the relative
rate of change of each loss. Other methods operate directly on gradients:
MGDA~\cite{sener2018mtl} casts multi-task learning as multi-objective
optimization, and
PCGrad~\cite{yu2020pcgrad} projects out conflicting gradient components between
tasks. GradNorm~\cite{chen2018gradnorm} instead learns task weights so that the
gradient norm of each weighted loss with respect to the last shared layer
tracks a common target scaled by the task's relative training rate, with a
single hyperparameter $\alpha$ controlling how strongly slower-training tasks
are pulled back toward the others. We adopt GradNorm because it balances tasks through
the shared operator backbone that all task-specific heads depend on, requires
only one additional hyperparameter, and adds no architectural components,
which makes it a natural fit for a shared LocalNO trunk with multiple
field-specific heads.

%% file: chapters/data_preparation.tex
\section{Data Preparation}
\label{sec: data_preparation}

Our dataset contains 616 Carrington rotations between 19 February 1975 and 21 December 2020, covering more than four complete solar cycles, derived from observations made by three instruments: the Kitt Peak Observatory (KPO), the SOHO/Michelson Doppler Imager (MDI), and the Solar Dynamics Observatory/Helioseismic and Magnetic Imager (HMI). The dataset contains a total of 907 samples from different instruments and Carrington rotations. Each instance consists of 8 solar wind components. These are the velocity field ($v$), magnetic field ($\mathbf{B}$), in three spherical directions ($r, \theta, \phi$) and scalar variables mass density ($\rho$) and the temperature ($T$).

\subsection{Data ReMeshing}
The data come from MAS simulations which uses a staggered mesh for different components. Therefore the physical locations of the field is different for different components. This staggered mesh logic benefits the algorithmic nature of MAS by speeding up derivative calculations. But this study relies on automatic differentiation to calculate derivatives with respect to input. Thus, there is a need to transform the field values to a common grid to learn interactive nature of components. We choose the shape $(110,128)$ as described as \texttt{MAIN} mesh grid locations in MAS, and Remesh the components.

One design choice of MAS includes zero field for components $v_\theta$ and $v_\phi$ at $30R_\odot$, which is converted to \texttt{HALF} mesh grid locations at $\approx 29.24R_\odot$ and $\approx 30.74R_\odot$ as physically consistent additive inverse fields of each other, then advanced forward through the heliosphere. However, this zero field captures no information. Thus, we choose to use the vector field for $v_\theta$ and $v_\phi$ at $30.74R_\odot$ to include the cross-correlation between $v_r$ and transverse velocity components.

\subsection{Data Processing pipeline}
 
The target variables are distributed in different physical ranges, suggesting the need for careful data preprocessing and transformation steps for training. Training the models without these transformations may lead to weaker correlation between the input and target variables as discussed in Section \ref{subsec: ablation_transformation}. To address this issue, we apply nonlinear transformation, sign-preserving $arcsinh$ transformation for signed scalar fields and Log transformation for positive scalar fields. The initial data distributions and the distributions after respective transformation is shown in Fig. \ref{fig:data_distribution} emphasizing the effect of data transformation.

In particular, for variables whose values can be both positive and negative and exhibit narrow-tailed distributions with magnitude less than 1, we apply a transform of the form
\begin{equation}
\tilde{x} = \begin{cases}
    arcsinh(\frac{x}{\sigma_x}), & \texttt{if signed scalar field} \\
    \log(1+x), & \texttt{if positive scalar field}
\end{cases}
\end{equation}

The $arcsinh$ transformation is applied to signed scalar fields, $v_{\theta}, v_{\phi}, \mathbf{B}_{\theta},$ and $ \mathbf{B}_{\phi}$. Log transformation is applied to positive scalar field, $\rho$ and $T$. This transformation expands the relative representation of small and medium-valued regions. Preserving sign is especially important in this setting because the directionality of the predicted quantities carries physical meaning and influences consistency across the reconstructed multi-field state. As an additional ablation, we also evaluate a uniform $arcsinh$ transformation for positive scalar fields as well, in Section \ref{subsec: ablation_transformation}. We use a 80/20 random train/test split grouped by Carrington rotation. All instrument-specific MAS products corresponding to the same Carrington rotation are assigned to the same split, preventing leakage across correlated samples and evaluates the model on genuinely unseen solar-rotation conditions. 

After transformation, each output channel is standardized independently using z-normalization, fitted on training data and transformed on testing data. The standardization stabilizes optimization across multiscale target variables. The predicted normalized target variables are then de-normalized and an inverse transformation is applied and the metrics are scaled to reconstruct actual physical scales in CGS unit system ($cm/s, G, g/cm^3,$ and $ K$ for $v, \mathbf{B}, \rho, $ and $T$ components respectively).

The resulting data pipeline therefore consists of five stages: first, extraction of the relevant boundary fields at 30 $R_\odot$; second, nonlinear data transformation to improve distributional spread; third, per-component standardization to place all target channels on comparable numerical scales; fourth, per-component de-standardization of predicted target variables; fifth, applying inverse transformation and scaling to physical units. This preprocessing pipeline plays an important role in stabilizing optimization and improving the quality of multi-field reconstruction as discussed in Section~\ref{subsec: ablation_transformation}.

%% file: chapters/working.tex
\section{Methodology}
\label{sec: methodology}

\subsection{Problem Formulation and Proposed Architecture}

We formulate solar boundary reconstruction as a supervised operator learning problem. Let $u = \left[v_r, \mathbf{B}_r\right]$ denote the observed input fields on the spherical boundary at 30 solar radii, where $v_r$ is the radial velocity and $\mathbf{B}_r$ is the radial magnetic field. The objective is 
to map these partial observations to the full target state:
\begin{equation}
y = \left[v_\theta, v_\phi, \mathbf{B}_\theta, \mathbf{B}_\phi, \rho, T\right].
\end{equation}

\begin{figure*}
    \centering
    \includegraphics[width=0.8\linewidth]{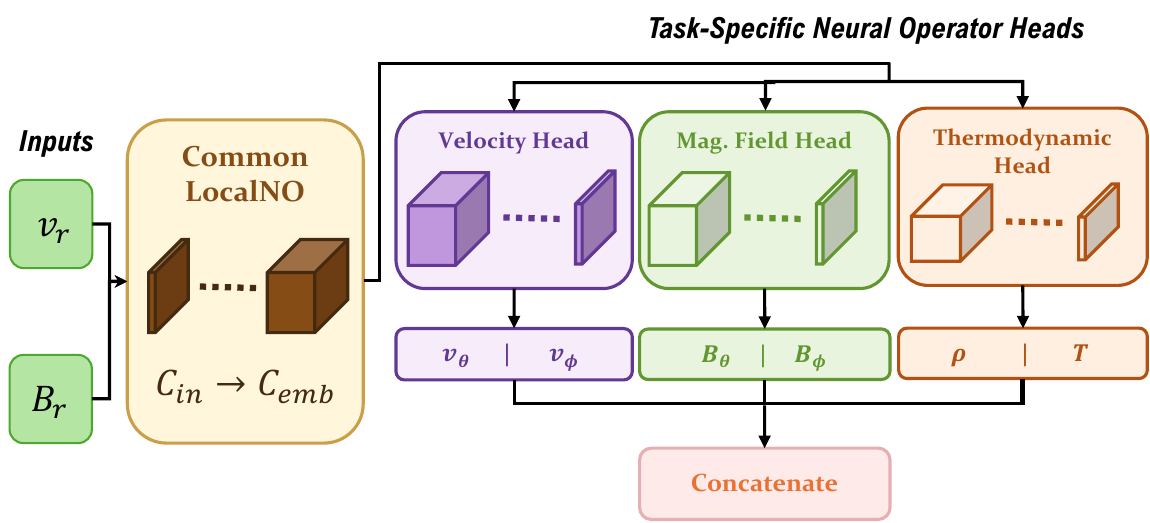}
    \caption{Model Architecture of the proposed methodology employing a common Neural Operator that takes input channels and maps them into latent channels. The output of common NO is fed into task specific heads for correlated variables.}
    \label{fig:model_arch}
\end{figure*}
The model architecture is shown in Fig. \ref{fig:model_arch}. The learning task is therefore not a scalar regression problem, but a structured field-to-field mapping in which the model must infer missing physical quantities from only a limited subset of observed variables. Our target model class is the LocalNO, which is particularly relevant for solar boundary reconstruction, where the missing target variables may depend strongly on local neighboring structure even though global coupling remains important. We employ L1 regularization with a weight of $10^{-8}$, the final loss is given by

$$   \mathcal{L}(\theta) = \sum_{i} w_i(t)\,\mathcal{L}_i + \lambda_{phys}\,\mathcal{L}_{\text{phys}}(\rho, T) + \lambda_{\ell_1}\,\mathcal{R}(\theta)$$

\subsection{GradNorm}
As discussed, the data used in this study is multiscale spanning up to $~10^{27}$ 
from density to velocity components in CGS units. GradNorm adaptively weighs the individual heads with reference to the last layer of shared network. This adaptive weighting helps to stabilize training to train data in different ranges. In this study, we implement GradNorm on transformed and standardized data. To evaluate its effectiveness when applied on different stages of data pipeline, we also explore GradNorm's ability to reconstruct when it is applied on physical CGS units in Section \ref{subsec: ablation_units} .

\subsection{Physics-based Constraints}

We incorporate 2 physics based constraints during training procedure. The first physics constraints is a relatively simple positivity constraint,given by Eq. \ref{eq: positivity_constraint}, for the thermodynamic density ($\rho$) and Temperature ($T$). This is due to the fact that these components are always positive and negative values for these breaks other physical constraints on data. 

\begin{equation}
    \mathcal{L}_{positivity} = \mathbb{E}[\max(0, -x_i)^2] 
    \label{eq: positivity_constraint}
\end{equation}

MAS simulations advances components $\rho$ and $T$ during the simulation run and calculates thermodynamic pressure $p$ using Eq. \ref{eq:  pressure_constraint}, where $P_0$ is the pressure factor ($=2$ in MAS units, assuming single fluid plasma as suggested in MAS). The second physics constraint is the incorporating consistency of thermodynamic pressure with respect to density and temperature.

The data loss for the thermodynamic variables is
\begin{equation}
  \mathcal{L}_{\text{data}}
  = \mathbb{E}\!\left[(\hat{\rho} - \rho)^2\right]
  + \mathbb{E}\!\left[(\hat{T} - T)^2\right].
\end{equation}

We consider the formulations of the physics constraint as:
\begin{align}
  \mathcal{L}_{\text{phys}} &= \mathcal{L}\big(f(\hat{\rho}, \hat{T}),\, f(\rho, T)\big), \label{eq:phys2}
\end{align}

where $f(\rho, T) = P_0\,\rho\,T$ is the ideal-gas equation of state. The model predicts $\hat \rho$ and $\hat T$, and pressure is derived from the predictions as
\begin{equation}
  \hat{p} = f(\hat{\rho}, \hat{T}) = P_0\,\hat{\rho}\,\hat{T}
  \label{eq: pressure_constraint}
\end{equation}
Using a squared-error penalty with the reference pressure $p = f(\rho, T)$ as in
Eq.~\ref{eq:phys2}, the physics loss is
\begin{equation}
  \mathcal{L}_{\text{phys}}
  = \mathbb{E}\!\left[(\hat{p} - p)^2\right]
  = \mathbb{E}\!\left[\left(P_0\,\hat{\rho}\,\hat{T} - P_0\,\rho\,T\right)^2\right].
\end{equation}

Because the product $\rho T$ does not separate into individual contributions of
$\rho$ and $T$, we work in log space, where the equation of state becomes additive,
\begin{equation}
  \log p = \log P_0 + \log \rho + \log T,
  \label{eq: working_physics_additive}
\end{equation}

 We define the log-residual of a quantity $x$ as
\begin{equation}
  \delta_x = \log \hat{x} - \log x,
\end{equation}
so that
\begin{equation*}
  \delta_\rho = \log \hat{\rho} - \log \rho, \ \ 
  \delta_T = \log \hat{T} - \log T, \ \ 
  \delta_p = \log \hat{p} - \log p.
\end{equation*}
The data losses become
\begin{align}
  \mathcal{L}_{\text{data}}(\rho) &= \mathbb{E}\!\left[(\log \hat{\rho} - \log \rho)^2\right] = \mathbb{E}\!\left[\delta_\rho^2\right],\\
  \mathcal{L}_{\text{data}}(T)    &= \mathbb{E}\!\left[(\log \hat{T} - \log T)^2\right]       = \mathbb{E}\!\left[\delta_T^2\right].
\end{align}

For the pressure residual,
\begin{align}
  \delta_p
  &= \log \hat{p} - \log p \nonumber\\
  &= \left(\cancel{\log P_0} + \log \hat{\rho} + \log \hat{T}\right)
   - \left(\cancel{\log P_0} + \log \rho + \log T\right) \nonumber\\
  &= \left(\log \hat{\rho} - \log \rho\right) + \left(\log \hat{T} - \log T\right) \nonumber\\
  &= \delta_\rho + \delta_T
\end{align}
and hence
\begin{equation}
  \mathcal{L}_{\text{phys}} = \mathbb{E}\!\left[\delta_p^2\right]
  = \mathbb{E}\!\left[(\delta_\rho + \delta_T)^2\right].
\end{equation}

Let $\gamma \ge 0$ be the regularization weight. Considering only $\rho$ and $T$,
the total loss is
\begin{align}
  \mathcal{L}_{\text{total}}
  &= \mathcal{L}_{\text{data}} + \gamma\,\mathcal{L}_{\text{phys}} \nonumber\\
  &= \mathcal{L}_{\text{data}}(\rho) + \mathcal{L}_{\text{data}}(T) + \gamma\,\mathcal{L}_{\text{phys}} \nonumber\\
  &= \mathbb{E}\!\left[\delta_\rho^2\right] + \mathbb{E}\!\left[\delta_T^2\right]
   + \gamma\,\mathbb{E}\!\left[(\delta_\rho + \delta_T)^2\right] \nonumber\\
  &= \mathbb{E}\!\left[\delta_\rho^2\right] + \mathbb{E}\!\left[\delta_T^2\right]
   + \gamma\,\mathbb{E}\!\left[\delta_\rho^2 + \delta_T^2 + 2\,\delta_\rho\,\delta_T\right] \nonumber\\
  &= \mathbb{E}\!\left[\delta_\rho^2\right] + \mathbb{E}\!\left[\delta_T^2\right]
   + \gamma\left(\mathbb{E}\!\left[\delta_\rho^2\right] + \mathbb{E}\!\left[\delta_T^2\right]
   + 2\,\mathbb{E}\!\left[\delta_\rho\,\delta_T\right]\right) \nonumber\\
  &= (1 + \gamma)\,\mathbb{E}\!\left[\delta_\rho^2\right]
   + (1 + \gamma)\,\mathbb{E}\!\left[\delta_T^2\right]
   + 2\gamma\,\mathbb{E}\!\left[\delta_\rho\,\delta_T\right].
\end{align}

Dividing by the positive constant $(1 + \gamma)$, which does not change the minimizer,
gives
\begin{align}
  \tilde{\mathcal{L}}_{\text{total}}
  &= \mathbb{E}\!\left[\delta_\rho^2\right] + \mathbb{E}\!\left[\delta_T^2\right]
  + \left(\frac{2\gamma}{1 + \gamma}\right)\,\mathbb{E}\!\left[\delta_\rho\,\delta_T\right]\nonumber\\
  &=\mathbb{E}\!\left[\delta_\rho^2\right] + \mathbb{E}\!\left[\delta_T^2\right]
  + \lambda_{phys}\,\mathbb{E}\!\left[\delta_\rho\,\delta_T\right] \nonumber
  \qquad\blacksquare
  \label{eq:final_physics}
\end{align}
The first two terms are the data losses; the third is a cross-moment term that penalizes density and temperature errors of the same sign.

%% file: chapters/experiments.tex
\begin{figure*}
    \centering
    \begin{subfigure}{\linewidth}
        \centering
        \includegraphics[width=\linewidth]{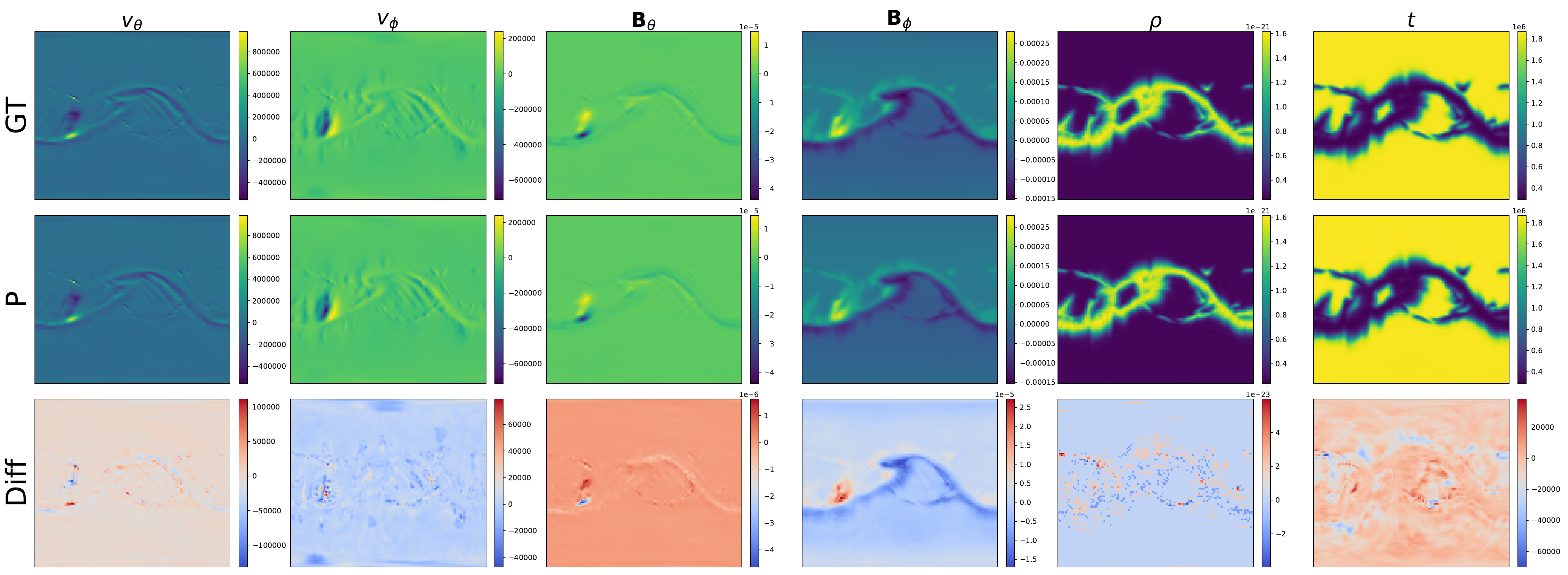}
        \caption{Carrington Rotation 1756 during low solar activity.}
        \label{fig:reconstruction_low_activity}
    \end{subfigure}
    \begin{subfigure}{\linewidth}
        \centering
        \includegraphics[width=\linewidth]{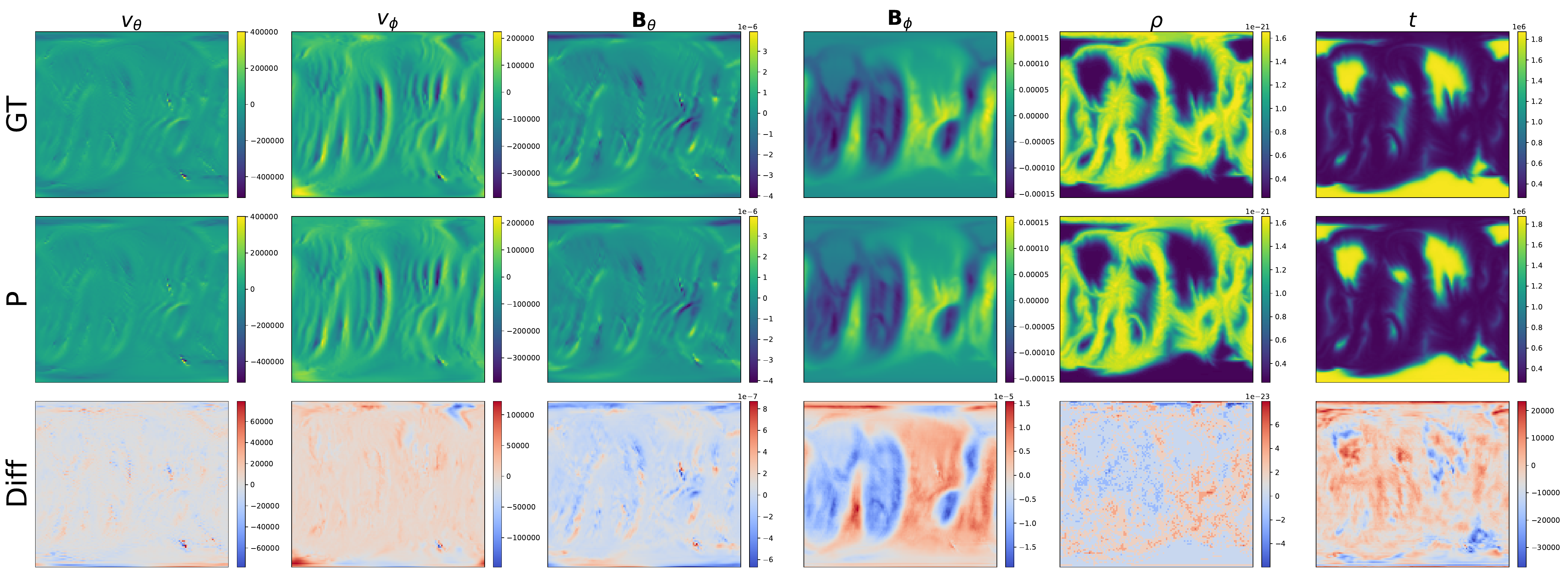}
        \caption{Carrington Rotation 2139 during high solar activity.}
        \label{fig:reconstruction_high_activity}
    \end{subfigure}

    \caption{Component-wise reconstruction of solar MHD state variables. In each subfigure, columns represent the target variables. The top row shows the ground truth (GT), the middle row shows the model prediction (P), and the bottom row shows the residual computed as $GT - P$.}
    \label{fig:reconstruction_low_high_activity}
\end{figure*}

\begin{table}[t]
  \centering
  \caption{Comparison with the baseline LocalNO~\cite{vignesh2026localnostatereconstruction}. GN: GradNorm task
  balancing; PC: physics (equation-of-state) constraint. Metrics are computed in
  physical CGS units and averaged over test samples and components. Best value
  per column in bold. $\uparrow$: higher is better; $\downarrow$: lower is better.}
  \label{tab:model_baseline_comparison}
  \setlength{\tabcolsep}{4pt}
  \begin{tabular*}{\linewidth}{@{\extracolsep{\fill}}lccccc}
    \toprule
    Model & PSNR $\uparrow$ & UQI $\uparrow$ & NNSE $\uparrow$ & EMD $\downarrow$ & ACC $\uparrow$ \\
    \midrule
    LocalNO~\cite{vignesh2026localnostatereconstruction} & 36.34          & 0.8767          & 0.8870          & 1366.80          & 0.8157          \\
    LocalNO + GN         & \textbf{42.04} & 0.9529          & \textbf{0.9918} & \textbf{1025.52} & \textbf{0.9960} \\
    LocalNO + PC   & 41.10          & 0.9546 & 0.9913          & 1435.59          & 0.9959          \\
    LocalNO + GN + PC & 41.85      & \textbf{0.9548}      & 0.9910       & 1073.93        & 0.9956       \\
    \bottomrule
  \end{tabular*}
\end{table}

\begin{figure}[t]
  \centering
  \begin{subfigure}{\linewidth}
    \centering
    \includegraphics[width=\linewidth]{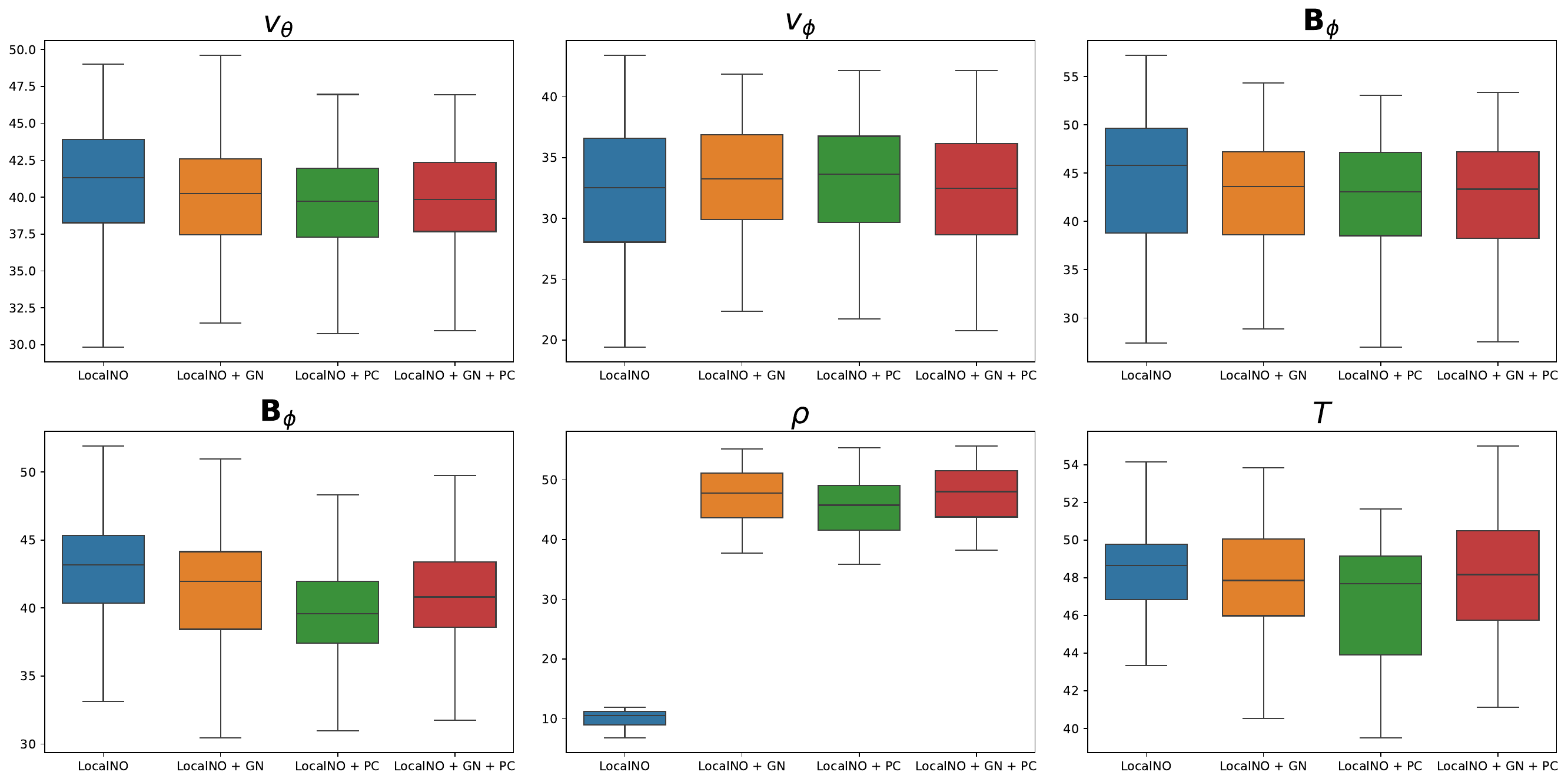}
    \caption{Distribution of PSNR values on test set}
    \label{fig:baseline_psnr}
  \end{subfigure}

  \begin{subfigure}{\linewidth}
    \centering
    \includegraphics[width=\linewidth]{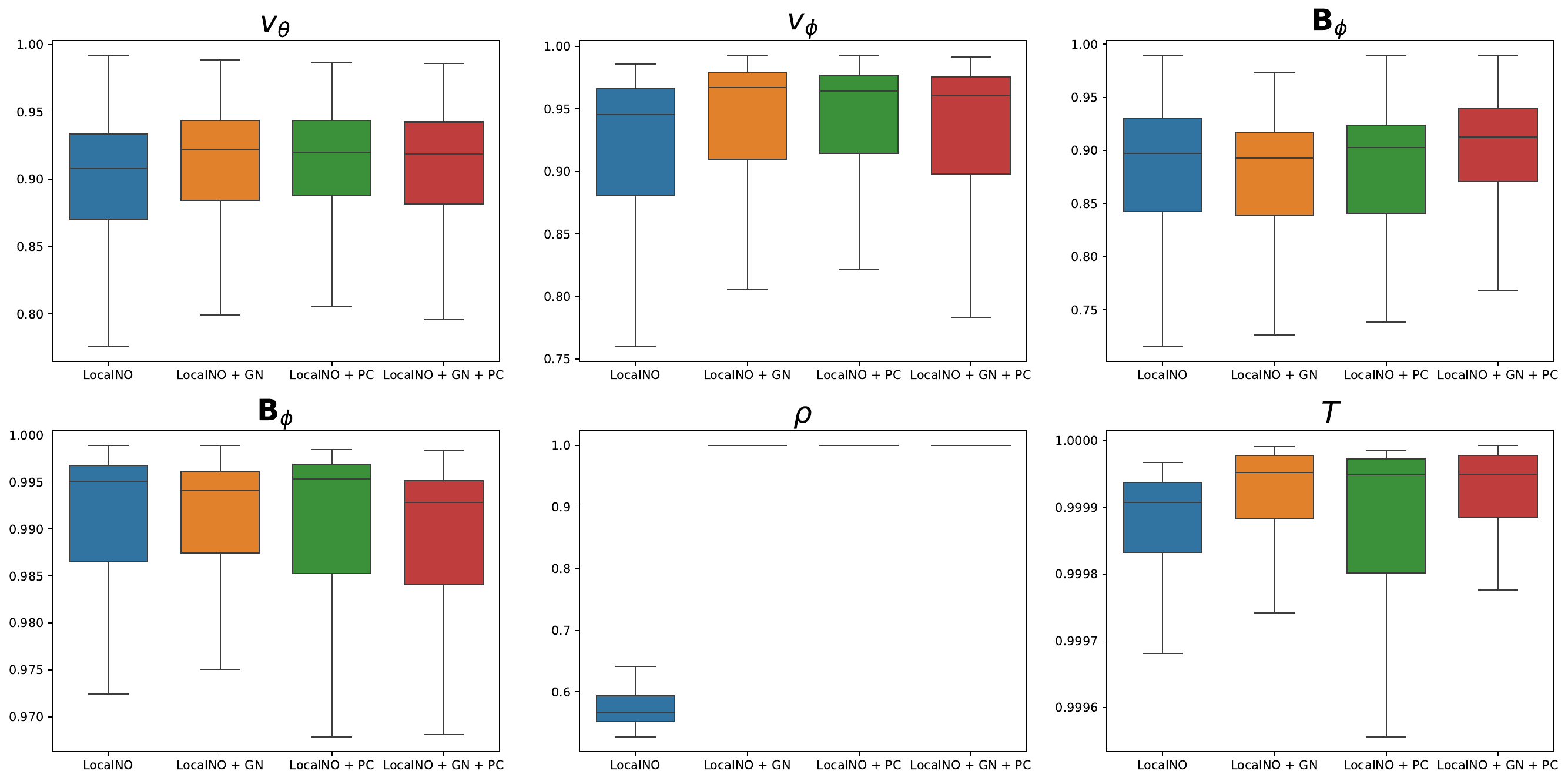}
    \caption{Distribution of UQI values on test set}
    \label{fig:baseline_uqi}
  \end{subfigure}

  \caption{Comparison of distribution of evaluation metrics with baseline model. GN: GradNorm; PC: Physics Constraint}
  \label{fig:baseline_distribution}
\end{figure}

\section{Experiments}
\label{sec:experiments}

\subsection{Experimental Setup}

We conduct experiments to evaluate the quality of reconstructing the six-dimensional solar magnetohydrodynamic target state from $v_r$ and $\mathbf{B}_r$ at 30 $R_\odot$. The models compared in this study include Local Neural Operator variants to demonstrate the applicability of GradNorm and Physical constraints on this problem setting. Baseline model include best-performing model architecture described in \cite{vignesh2026localnostatereconstruction} without GradNorm and without physical constraints. Other models include models with GradNorm but without Physical constraints, and model with GradNorm and physical losses. The models without GradNorm implemented use substantially less space than with GradNorm. This memory overhead can be attributed to $3$ extra graph traversals, for each task head in the multitask learning framework, but further investigation on the memory requirements and memory optimization lies beyond the scope of this study.  

All models are trained on the same preprocessed dataset and evaluated using the same protocol to ensure a fair comparison. All models are trained for 100 epochs using the same hyper-parameters like \texttt{n\_modes = }$(110,128)$, Tucker Factorization, \texttt{batch\_size=}$16$, \texttt{n\_layers=}$4$, \texttt{lr=}$1e-4$, and Adam optimizer. The focus of the experiments is on field reconstruction quality rather than computational speed alone. Because the outputs are multi-field and spatially structured, evaluation must capture both per-sample fidelity and per-component behavior. All models are trained on \texttt{NVIDIA} A40 GPUs with 48 GB of GPU memory, \texttt{PyTorch 2.11.0}, and \texttt{neuraloperator v2.0.0} package for operator models.

\subsection{Evaluation Metrics}

To comprehensively assess reconstruction quality, we report multiple complementary metrics, including Peak Signal-to-Noise Ratio (PSNR), Universal Quality Index (UQI)~\cite{uiqi}, Earth Mover's Distance (EMD) \cite{emv}, Anomaly Correlation Coefficient (ACC), and Normalized Nash-Sutcliffe Efficiency (NNSE) \cite{nnse}. These metrics are computed sample-wise and component-wise in physical CGS units to get a better understanding of the model performance on the multiscale data. The metrics measure the quality of reconstructing an entire example across all spatial locations, while revealing individual component-wise distribution of the predicted variables. This distinction is important because a model may achieve good average performance overall while failing on specific target components.

PSNR measures reconstruction fidelity in terms of signal-to-noise ratio and is especially useful for quantifying pixel-level similarity. UQI captures structural similarity and perceptual consistency, which are important when assessing whether predicted fields preserve spatial organization rather than only numerical closeness.

%% file: chapters/ablation.tex
\section{Ablation Study}
\label{sec: ablation}

\subsection{Data Transformation}
\label{subsec: ablation_transformation}

\begin{table}[t]
  \centering
  \caption{Ablation on the transform applied to the positive-definite fields
  $\rho$ and $T$; sign-indefinite fields use the scaled $\operatorname{arcsinh}$
  in both settings. All models use GradNorm on standardized targets and the
  physics constraint ($\lambda_{phys} = 0.1$). Metrics are computed in physical CGS
  units and averaged over test samples and components. Best value per column in
  bold. $\uparrow$: higher is better; $\downarrow$: lower is better.}
  \label{tab:ablation_transform}
  \footnotesize\setlength{\tabcolsep}{3pt}
  \begin{tabular}{lccccc}
    \toprule
    $\rho, T$ transform & PSNR $\uparrow$ & UQI $\uparrow$ & NNSE $\uparrow$ & EMD $\downarrow$ & ACC $\uparrow$ \\
    \midrule
    $\operatorname{arcsinh}$ & 40.78          & \textbf{0.9574} & \textbf{0.9915} & 1906.63          & \textbf{0.9959} \\
    $\log$ & \textbf{41.85} & 0.9548          & 0.9910          & \textbf{1073.93} & 0.9956          \\
    \bottomrule
  \end{tabular}
\end{table}

\begin{figure}
  \centering
  \begin{subfigure}{\linewidth}
    \centering
    \includegraphics[width=\linewidth]{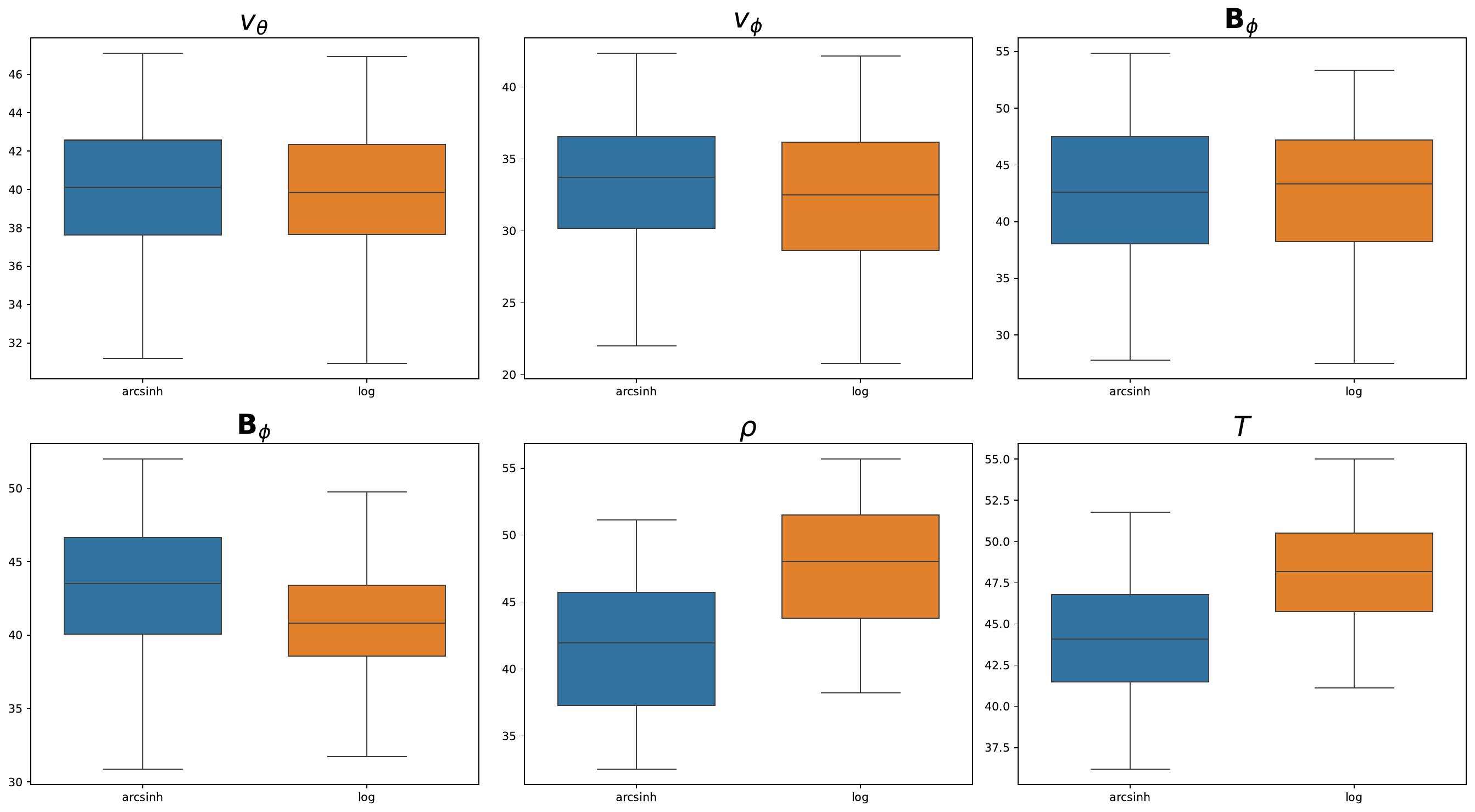}
    \caption{Distribution of per-sample PSNR for each target component with the
    $\log$ (orange) and $\operatorname{arcsinh}$ (blue) transforms applied to $\rho$ and $T$.}
    \label{fig:transform_psnr}
  \end{subfigure}

  \vspace{0.5em}

  \begin{subfigure}{\linewidth}
    \centering
    \includegraphics[width=\linewidth]{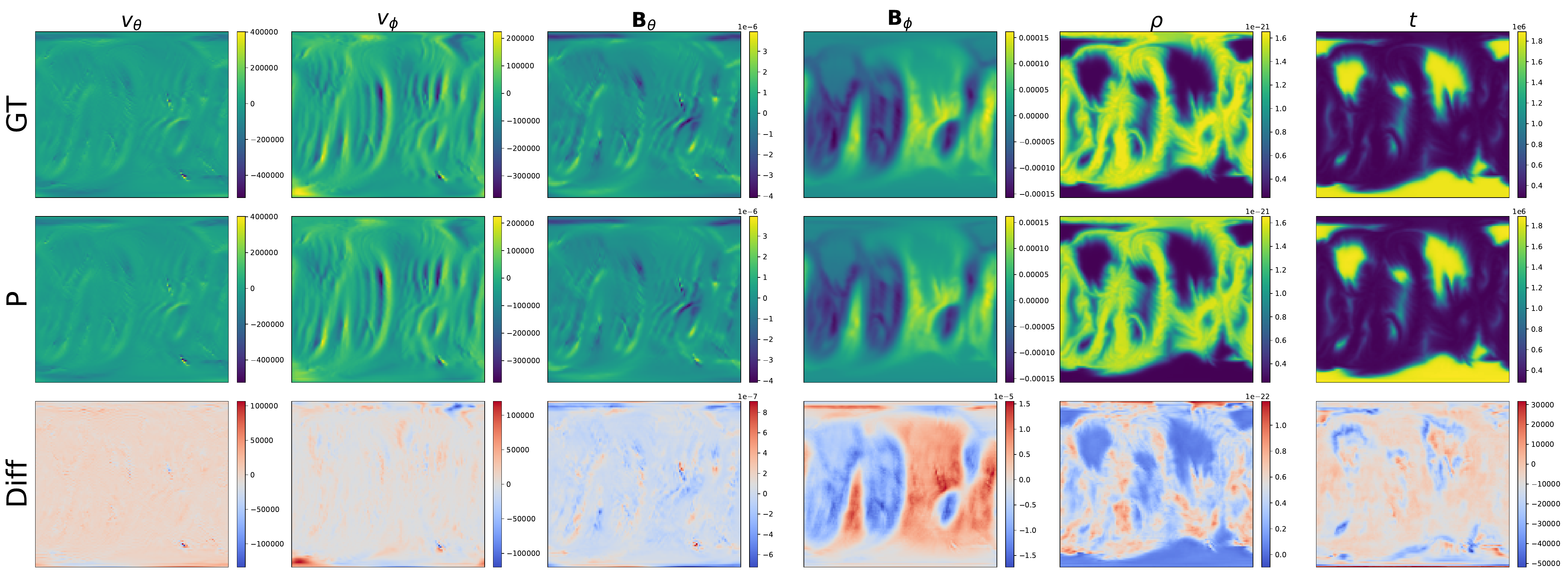}
    \caption{Component-wise reconstruction with the $\operatorname{arcsinh}$
    transform. Rows show the ground truth (GT), the prediction (P), and the
    residual $\mathrm{GT} - \mathrm{P}$.}
    \label{fig:transform_recon}
  \end{subfigure}

  \caption{Effect of the transform applied to the positive-definite fields
  $\rho$ and $T$. (a) PSNR distributions over the test set. (b)
  Reconstruction of Carrington rotation 2139 using the $\operatorname{arcsinh}$ transform.}
  \label{fig:transform}
\end{figure}

The positive-definite thermodynamic fields $\rho$ and $T$ span several orders
of magnitude, whereas the sign-indefinite components $v_\theta, v_\phi,
B_\theta, B_\phi$ are concentrated around zero with heavy tails
(Fig.~\ref{fig:data_distribution}). Our default pipeline applies the scaled
$\operatorname{arcsinh}$ transform to sign-indefinite fields and the natural
logarithm to $\rho$ and $T$; the logarithm is also the representation in which
the equation of state becomes additive (Eq.~\eqref{eq: working_physics_additive}). As an ablation, we
replace the logarithm with the same scaled $\operatorname{arcsinh}$ transform
for $\rho$ and $T$, giving a uniform transform across all six targets. Since
$\operatorname{arcsinh}(x/\sigma_x) \approx \log(2x/\sigma_x)$ for
$x \gg \sigma_x$, the two choices differ mainly for values near or below the
scale $\sigma_x$, which is where the reconstructions are compared as shown in Tab. \ref{tab:ablation_transform}. Fig. \ref{fig:transform_psnr} shows the component-wise distribution of PSNR values across the test dataset and Fig. \ref{fig:transform_recon} shows the reconstructed field values. The reconstruction for log transform is shown in Fig. \ref{fig:reconstruction_high_activity}

\subsection{GradNorm on code units v/s physical units}
\label{subsec: ablation_units}

\begin{table}
  \centering
  \caption{Ablation on the unit system in which GradNorm balances the task heads.
  All models use the physics constraint ($\lambda_{phys} = 0.1$). Metrics are computed in
  physical CGS units and averaged over test samples and components. Best value per
  column in bold. $\uparrow$: higher is better; $\downarrow$: lower is better.}
  \label{tab:units}
  \footnotesize\setlength{\tabcolsep}{3pt}
  \begin{tabular}{lccccc}
    \toprule
    GN units& PSNR $\uparrow$ & UQI $\uparrow$ & NNSE $\uparrow$ & EMD $\downarrow$ & ACC $\uparrow$ \\
    \midrule
    None  & 41.10          & 0.9546          & \textbf{0.9913} & $1.44{\times}10^{3}$          & \textbf{0.9959} \\
    MAS  & \textbf{41.85} & \textbf{0.9548} & 0.9910          & $\mathbf{1.07{\times}10^{3}}$ & 0.9956          \\
    CGS  & 5.67           & 0.6143          & 0.6579          & $4.68{\times}10^{6}$          & 0.6639          \\
    \bottomrule
  \end{tabular}
\end{table}

Since GradNorm adaptively weighs loss for the individual task heads (velocity, magnetic field and thermodynamic), it is a natural progression to investigate the limits on the ability of GradNorm on multi-scale data used in this study. We investigate the usefulness of GradNorm and the optimal positioning of GradNorm into the loss paradigm by applying GradNorm in MAS code units and Physical (CGS) units. MAS code units keep all fields on more comparable scales than physical units.

GradNorm balances tasks through the norms of their loss gradients, so its
behavior depends on the numerical scale at which each head's loss is
evaluated. Standardized MAS code units keep all fields within a few orders of magnitude of
each other, whereas in CGS units the fields differ by up to
$\sim\!10^{27}$ (e.g., $\rho \sim 10^{-21}\,\mathrm{g\,cm^{-3}}$ versus
$T \sim 10^{6}\,\mathrm{K}$). We therefore compare applying GradNorm to per-task-head
losses computed in standardized units against the
same losses computed in CGS units, keeping all other settings fixed. In CGS
units, a head's loss can be dominated by its largest-magnitude field (for the
thermodynamic head, $T$ over $\rho$), which GradNorm cannot correct because it
reweights heads, not fields within a head.

Applying GradNorm in standardized units yields the best PSNR, UQI, and EMD
(Tab.~\ref{tab:units}), improving PSNR by $0.75$\,dB and reducing EMD by
$25\%$ relative to training without GradNorm, while NNSE and ACC remain within
$0.0003$. In contrast, applying GradNorm in CGS units causes training to
collapse: PSNR drops to $5.67$\,dB. The per-head losses span many orders of magnitude in CGS units, and the weights GradNorm would need to equalize their gradient norms differ by a similar factor. These weights learned by gradient descent cannot adapt over such a range, and the largest-magnitude losses dominate optimization. GradNorm therefore requires losses on comparable numerical scales, which MAS code units provide.

\subsection{GradNorm $\alpha$ value}
\label{subsec: ablation_alpha}

\begin{figure}
    \centering
    \includegraphics[width=\linewidth]{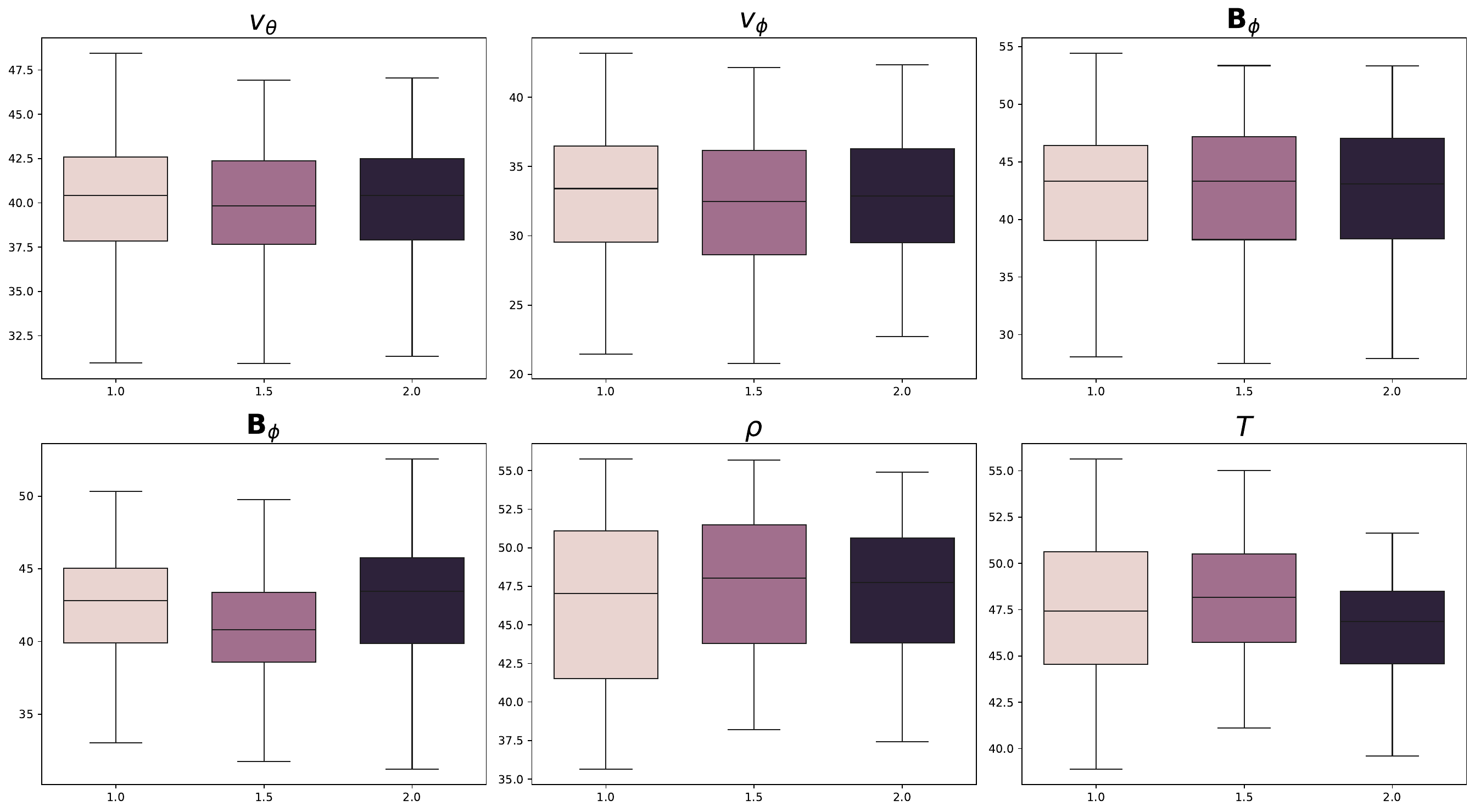}
    \caption{Ablation study on grad norm alpha ($\alpha \in \{1, 1.5, 2\}$) showing PSNR metric. }
    \label{fig:ablation_alpha_psnr}
\end{figure}

The hyperparameter $\alpha$ sets how strongly GradNorm pulls tasks that train
more slowly than average back toward the others: $\alpha = 0$ enforces equal
gradient norms across heads regardless of training progress, and larger values
increasingly favor heads whose loss has decreased least relative to its initial
value. We evaluate $\alpha \in \{1, 1.5, 2\}$, which covers the range reported
as effective in the original GradNorm study \cite{chen2018gradnorm}. Results shown in Fig.  \ref{fig:ablation_alpha_psnr} show $\alpha=1.5$ performed best.

\vspace{-0.3em}
\subsection{Weight of Physical constraint}
\label{subsec: ablation_physics_lambda}
\begin{figure}
    \centering
    \includegraphics[width=\linewidth]{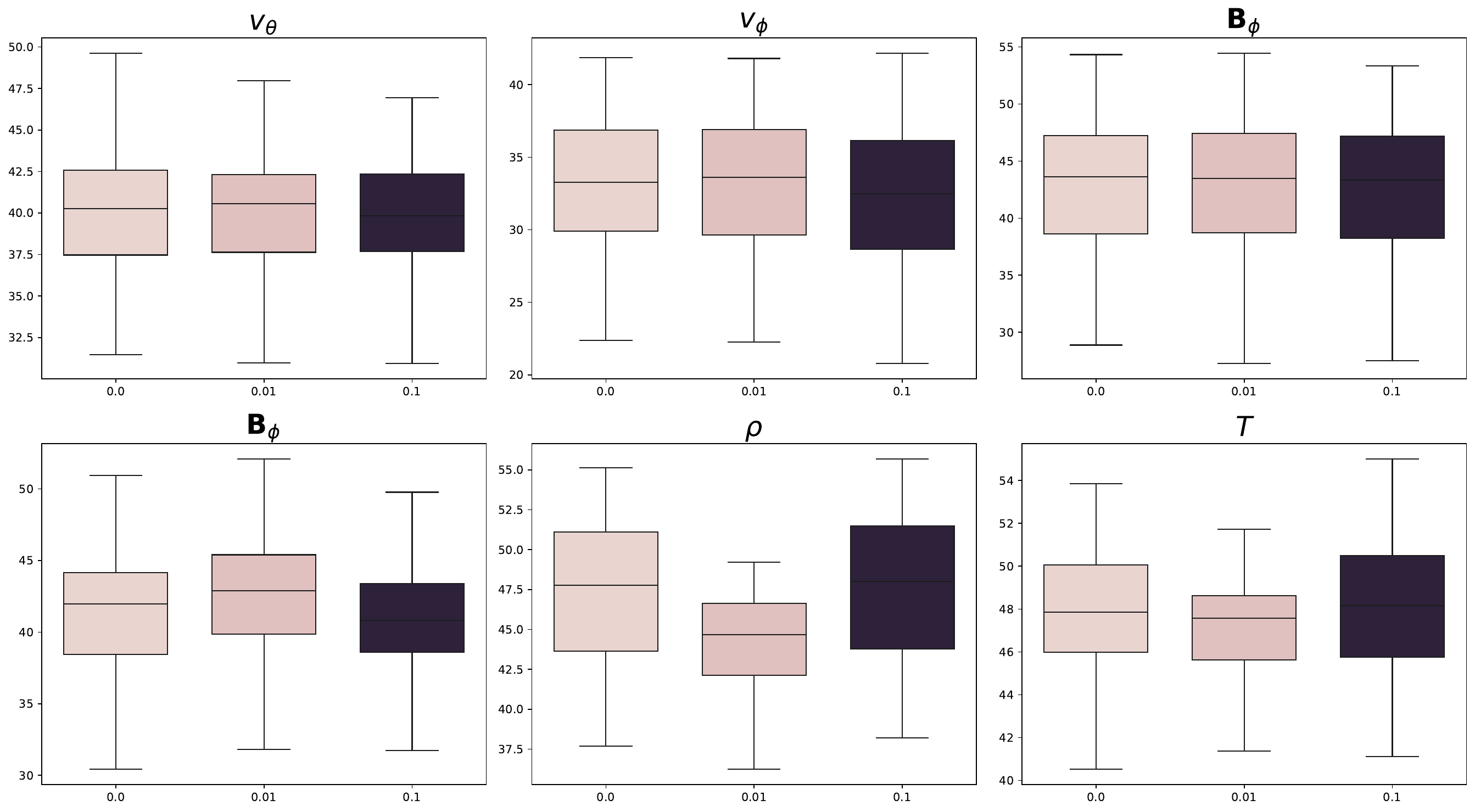}
    \caption{Hyper-parameter ($\lambda_{phys} \in \{0,0.01, 0.1\}$) tuning for physics constraint}
    \label{fig:ablation_lambda_physics}
\end{figure}

\noindent
We investigate the contribution of the strength of enforcing physical constraints on model performance by varying regularization hyperparameter $\lambda_{phys} \in \{0, 0.01, 0.1\}$ as shown in Fig. \ref{fig:ablation_lambda_physics} and Tab. \ref{tab:pressure_lambda} . The value $0$ represents no pressure loss incorporation.

\begin{table}[t]
  \centering
  \caption{Effect of the pressure-constraint weight $\lambda_{phys}$ on reconstruction quality
  (test set, averaged over samples and components).
  $\uparrow$: higher is better; $\downarrow$: lower is better.}
  \label{tab:pressure_lambda}
  \begin{tabular}{lccccc}
    \toprule
    $\lambda_{phys}$& PSNR $\uparrow$ & UQI $\uparrow$ & NNSE $\uparrow$ & EMD $\downarrow$ & ACC $\uparrow$ \\
    \midrule
    0 &  42.04 & 0.9529 & 0.9918 & 1026 & 0.9960\\
    0.01 & 41.63 & 0.9597 & 0.9920 & 1267 & 0.9961 \\
    0.1 & 41.85 & 0.9548 & 0.9910 & 1074 & 0.9956 \\
    \bottomrule
  \end{tabular}
\end{table}

\begin{figure}
  \centering
  \begin{subfigure}{\linewidth}
    \centering
    \includegraphics[width=\linewidth]{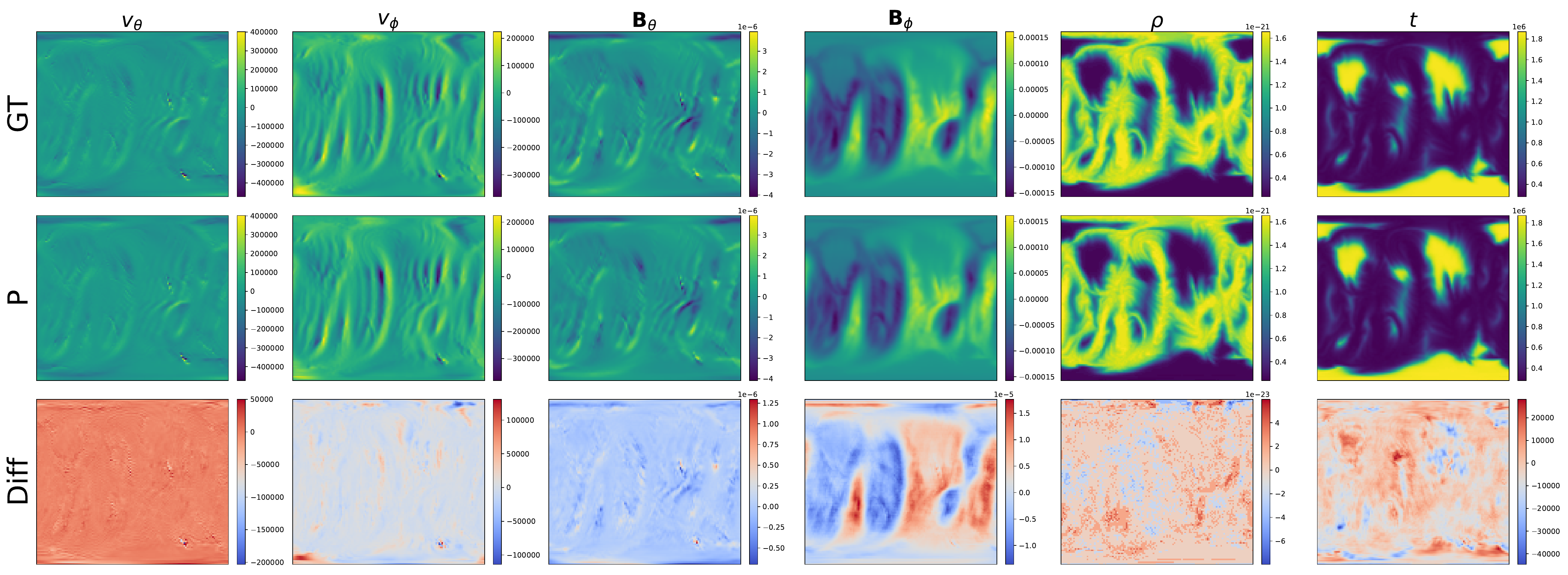}
    \caption{LocalNO + GN ($\lambda_{phys} = 0$).}
    \label{fig:phys_gn}
  \end{subfigure}

  \begin{subfigure}{\linewidth}
    \centering
    \includegraphics[width=\linewidth]{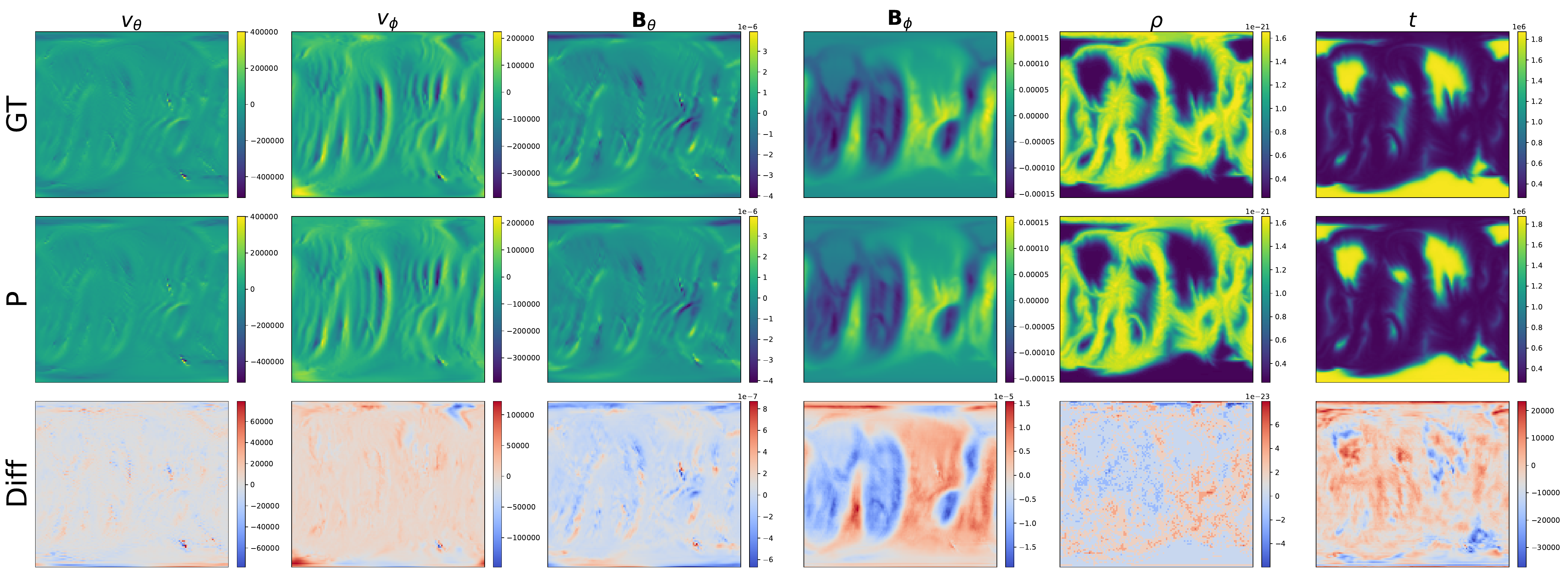}
    \caption{LocalNO + GN + PC ($\lambda_{phys} = 0.1$).}
    \label{fig:phys_gnpc}
  \end{subfigure}
    \caption{Effect of the physics constraint on reconstruction for
  Carrington rotation 2139. Rows in each panel show the ground truth
  (GT), the prediction (P), and the residual $\mathrm{GT} - \mathrm{P}$.
  (a) GradNorm only. (b) GradNorm with the physics constraint.}
  \label{fig:physics_ablation}
\end{figure}

%% file: chapters/discussion.tex
\section{Results and Discussion}
\label{sec: discussion}

Tab.~\ref{tab:model_baseline_comparison} and Fig.~\ref{fig:baseline_distribution} compare the variants with the baseline. The baseline from \cite{vignesh2026localnostatereconstruction} fails to reconstruct density (PSNR$\approx 10$\,dB), which accounts for its lower aggregate scores and all variants trained with the present pipeline recover $\rho$ accurately (PSNR $\approx 47$\,dB), while on the remaining components the baseline performs comparably. The baseline's failure on density (Fig.~\ref{fig:baseline_distribution}) illustrates the difficulty of multi-scale targets. Density spans values of order $10^{-21}\,\mathrm{g\,cm^{-3}}$, many orders of magnitude below the other fields, so its errors contribute almost nothing to an unbalanced objective unless the data pipeline places it on a comparable scale. All models trained with the present pipeline, which applies a log transform and per-channel standardization, recover $\rho$ accurately indicating that representation of the targets is a prerequisite for either mechanism to be effective. 

Fig. \ref{fig:physics_ablation} shows the reconstruction qualities of model with (\ref{fig:phys_gnpc}) and without (\ref{fig:phys_gn}) physics constraints. The components involved in the constraint ($\rho$ and $T$) show lower residual maps indicating better reconstruction of these variables. The modest effect of the physics constraint is consistent with its analytical form as it adds only the cross-moment term with weight, an order of magnitude smaller than the data losses, acting as a mild regularizer, rather than as a dominant training signal. Among models trained with the same pipeline, GradNorm stabilizes physics-constrained training, relative to the physics constraint alone, it improves the PSNR of $\rho$, $T$, and $\mathbf{B}_\phi$.

\noindent
Although this work presents a promising approach, it has several limitations. First, the method is evaluated only on MAS simulations, not on observational data. Second, the only physical relation enforced is the equation of state; constraints involving spatial derivatives, such as $\nabla \cdot \mathbf{B} = 0$ or Amp\`ere's law, cannot be applied because the dataset provides a single radial shell and therefore no radial gradients. Third, the model is trained and evaluated at a single grid resolution and applying it to higher-resolution simulations would require additional remeshing. Finally, because all heads share a common backbone, constraining one group of variables can adversely affect others: applying the equation-of-state constraint to $\rho$ and $T$ slightly reduces reconstruction quality for $\mathbf{B}_\phi$ (Fig.~\ref{fig:ablation_lambda_physics}). This suggests that constraints coupling the magnetic and thermodynamic fields are needed to enforce self-consistent relationships across all variables.  

%% file: chapters/conclusion.tex
\section{Conclusion}

This work studied the problem of reconstructing the solar MHD boundary state at 30 solar radii from only radial velocity and radial magnetic field. This reconstructed state is intended to serve as a boundary condition for future heliospheric simulations. Our findings indicate that model design choices strongly affect reconstruction quality. In particular, GradNorm stabilizes physics-constrained training, improving the reconstruction of density, temperature, and the azimuthal magnetic field relative to the constraint alone, while the equation-of-state constraint slightly improves the thermodynamic fields. The ablation over the placement of GradNorm in the data pipeline shows that it must operate on standardized losses: training collapses when applied in physical CGS units (PSNR 5.7 dB versus 41.9 dB). We additionally tuned the GradNorm parameter $\alpha$ and the physics weight $\lambda_{phys}$ for optimal values of these hyperparameters. 

Overall, these results support the use of operator-learning surrogates for partial boundary state reconstruction in solar physics and show that adaptive task balancing allows physical constraints to be incorporated without degrading reconstruction accuracy. In future work, the learned reconstructions can be integrated into downstream heliospheric simulation pipelines, and additional physics-aware constraints may be incorporated to further improve consistency and generalization.

%% file: main.bib
@misc{sathia2026solarwindprediction,
  author       = {Sathia, Vignesh Kumar Pandian},
  title        = {{solar\_wind\_prediction}},
  year         = {2026},
  howpublished = {\url{https://github.com/vignesh-0510/solar_wind_prediction}},
  note         = {GitHub repository, accessed 20 July 2026}
}

@article{arge2000,
author = {Arge, C. N. and Pizzo, V. J.},
title = {Improvement in the prediction of solar wind conditions using near-real time solar magnetic field updates},
journal = {Journal of Geophysical Research: Space Physics},
volume = {105},
number = {A5},
pages = {10465-10479},
doi = {https://doi.org/10.1029/1999JA000262},
url = {https://agupubs.onlinelibrary.wiley.com/doi/abs/10.1029/1999JA000262},
eprint = {https://agupubs.onlinelibrary.wiley.com/doi/pdf/10.1029/1999JA000262},
year = {2000}
}

@article{arge2003,
    author = {Arge, Charles N. and Odstrcil, Dusan and Pizzo, Victor J. and Mayer, Leslie R.},
    title = {Improved Method for Specifying Solar Wind Speed Near the Sun},
    journal = {AIP Conference Proceedings},
    volume = {679},
    number = {1},
    pages = {190-193},
    year = {2003},
    month = {09},
    issn = {0094-243X},
    doi = {10.1063/1.1618574},
    url = {https://doi.org/10.1063/1.1618574},
    eprint = {https://pubs.aip.org/aip/acp/article-pdf/679/1/190/11484695/190_1_online.pdf},
}

@inproceedings{bonev2023sfno,
  title={Spherical fourier neural operators: Learning stable dynamics on the sphere},
  author={Bonev, Boris and Kurth, Thorsten and Hundt, Christian and Pathak, Jaideep and Baust, Maximilian and Kashinath, Karthik and Anandkumar, Anima},
  booktitle={International conference on machine learning},
  pages={2806--2823},
  year={2023},
  organization={PMLR}
}

@article{benner2015survey,
  title={A survey of projection-based model reduction methods for parametric dynamical systems},
  author={Benner, Peter and Gugercin, Serkan and Willcox, Karen},
  journal={SIAM review},
  volume={57},
  number={4},
  pages={483--531},
  year={2015},
  publisher={SIAM}
}

@article{cuomo2022scientific,
  title={Scientific machine learning through physics--informed neural networks: Where we are and what’s next},
  author={Cuomo, Salvatore and Di Cola, Vincenzo Schiano and Giampaolo, Fabio and Rozza, Gianluigi and Raissi, Maziar and Piccialli, Francesco},
  journal={Journal of Scientific Computing},
  volume={92},
  number={3},
  pages={88},
  year={2022},
  publisher={Springer}
}

@article{cai2021physics,
  title={Physics-informed neural networks (PINNs) for fluid mechanics: A review},
  author={Cai, Shengze and Mao, Zhiping and Wang, Zhicheng and Yin, Minglang and Karniadakis, George Em},
  journal={Acta Mechanica Sinica},
  volume={37},
  number={12},
  pages={1727--1738},
  year={2021},
  publisher={Springer}
}

@InProceeding{chen2018gradnorm,
  title = 	 {{G}rad{N}orm: Gradient Normalization for Adaptive Loss Balancing in Deep Multitask Networks},
  author =       {Chen, Zhao and Badrinarayanan, Vijay and Lee, Chen-Yu and Rabinovich, Andrew},
  booktitle = 	 {Proceedings of the 35th International Conference on Machine Learning},
  pages = 	 {794--803},
  year = 	 {2018},
  editor = 	 {Dy, Jennifer and Krause, Andreas},
  volume = 	 {80},
  series = 	 {Proceedings of Machine Learning Research},
  month = 	 {10--15 Jul},
  publisher =    {PMLR},
  url = 	 {https://proceedings.mlr.press/v80/chen18a.html},
  
}

@Inbook{cinelli2021vae,
author="Pinheiro Cinelli, Lucas
and Ara{\'u}jo Marins, Matheus
and Barros da Silva, Eduardo Ant{\'u}nio
and Lima Netto, S{\'e}rgio",
title="Variational Autoencoder",
bookTitle="Variational Methods for Machine Learning with Applications to Deep Networks",
year="2021",
publisher="Springer International Publishing",
address="Cham",
pages="111--149",
isbn="978-3-030-70679-1",
doi="10.1007/978-3-030-70679-1_5",
url="https://doi.org/10.1007/978-3-030-70679-1_5"
}

@inproceedings{du2024glno,
  title={Global-local fourier neural operator for accelerating coronal magnetic field model},
  author={Du, Yutao and Li, Qin and Gnanasambandam, Raghav and Du, Mengnan and Wang, Haimin and Shen, Bo},
  booktitle={2024 IEEE International Conference on Big Data (BigData)},
  pages={1964--1971},
  year={2024},
  organization={IEEE}
}

@article{ de629solardenoising,
	author = {{Díaz Baso, C. J.} and {de la Cruz Rodríguez, J.} and {Danilovic, S.}},
	title = {Solar image denoising with convolutional neural networks},
	DOI= "10.1051/0004-6361/201936069",
	url= "https://doi.org/10.1051/0004-6361/201936069",
	journal = {Astronomy and Astrophysics},
	year = 2019,
	volume = 629,
	pages = "A99",
}

@ARTICLE{enlil2023,
    
AUTHOR={Odstrcil, Dusan },
           
TITLE={Heliospheric 3-D MHD ENLIL simulations of multi-CME and multi-spacecraft events},
          
JOURNAL={Frontiers in Astronomy and Space Sciences},
          
VOLUME={Volume 10 - 2023},
  
YEAR={2023},
  
URL={https://www.frontiersin.org/journals/astronomy-and-space-sciences/articles/10.3389/fspas.2023.1226992},
  
DOI={10.3389/fspas.2023.1226992},
  
ISSN={2296-987X}}

@article{frangos2010surrogate,
  title={Surrogate and reduced-order modeling: a comparison of approaches for large-scale statistical inverse problems},
  author={Frangos, Michalis and Marzouk, Youssef and Willcox, Karen and van Bloemen Waanders, Bart},
  journal={Large-Scale Inverse Problems and Quantification of Uncertainty},
  pages={123--149},
  year={2010},
  publisher={Wiley Online Library}
}

@misc{faroughi:2023:pgml3,
      title={Physics-Guided, Physics-Informed, and Physics-Encoded Neural Networks in Scientific Computing}, 
      author={Salah A Faroughi and Nikhil Pawar and Celio Fernandes and Maziar Raissi and Subasish Das and Nima K. Kalantari and Seyed Kourosh Mahjour},
      year={2023},
      eprint={2211.07377},
      archivePrefix={arXiv},
      primaryClass={cs.LG},
      url={https://arxiv.org/abs/2211.07377}, 
}

@book{gramacy2020surrogates,
  title={Surrogates: Gaussian process modeling, design, and optimization for the applied sciences},
  author={Gramacy, Robert B},
  year={2020},
  publisher={Chapman and Hall/CRC}
}

@article{guo:2024:penn2,
  title={Learning dense gas-solids flows with physics-encoded neural network model},
  author={Guo, Xiaolin and Hu, Chenshu and Dai, Yuyang and Xu, Hongbo and Zeng, Lingfang},
  journal={Chemical Engineering Journal},
  volume={485},
  pages={150072},
  year={2024},
  publisher={Elsevier}
}

@article{
kossaifi2023tfno,
title={Multi-Grid Tensorized Fourier Neural Operator for High- Resolution {PDE}s},
author={Jean Kossaifi and Nikola Borislavov Kovachki and Kamyar Azizzadenesheli and Anima Anandkumar},
journal={Transactions on Machine Learning Research},
issn={2835-8856},
year={2024},
url={https://openreview.net/forum?id=AWiDlO63bH},
note={}
}

@inproceedings{kendall2018multi,
  title     = {Multi-Task Learning Using Uncertainty to Weigh Losses for Scene Geometry and Semantics},
  author    = {Kendall, Alex and Gal, Yarin and Cipolla, Roberto},
  booktitle = {Proceedings of the IEEE Conference on Computer Vision and Pattern Recognition (CVPR)},
  pages     = {7482--7491},
  year      = {2018}
}

@inproceedings{
liu2024lno,
title={Neural operators with localized integral and differential kernels},
author={Miguel Liu-Schiaffini and Julius Berner and Boris Bonev and Thorsten Kurth and Kamyar Azizzadenesheli and Anima Anandkumar},
booktitle={ICLR 2024 Workshop on AI4DifferentialEquations In Science},
year={2024},
url={https://openreview.net/forum?id=fTOeB5L4PP}
}

@InProceedings{liu2019mtan,
author = {Liu, Shikun and Johns, Edward and Davison, Andrew J.},
title = {End-To-End Multi-Task Learning With Attention},
booktitle = {Proceedings of the IEEE/CVF Conference on Computer Vision and Pattern Recognition (CVPR)},
month = {June},
year = {2019}
}

@article{li2020fno, title={Fourier Neural Operator for Parametric Partial Differential Equations}, DOI={10.48550/arXiv.2010.08895}, publisher={arXiv}, author={Li, Zongyi and Kovachki, Nikola and Azizzadenesheli, Kamyar and Liu, Burigede and Bhattacharya, Kaushik and Stuart, Andrew and Anandkumar, Anima}, year={2020}, month=oct }

@inproceedings{li2023gino,
 author = {Li, Zongyi and Kovachki, Nikola and Choy, Chris and Li, Boyi and Kossaifi, Jean and Otta, Shourya and Nabian, Mohammad Amin and Stadler, Maximilian and Hundt, Christian and Azizzadenesheli, Kamyar and Anandkumar, Animashree},
 booktitle = {Advances in Neural Information Processing Systems},
 editor = {A. Oh and T. Naumann and A. Globerson and K. Saenko and M. Hardt and S. Levine},
 pages = {35836--35854},
 publisher = {Curran Associates, Inc.},
 title = {Geometry-Informed Neural Operator for Large-Scale 3D PDEs},
 url = {https://proceedings.neurips.cc/paper_files/paper/2023/file/70518ea42831f02afc3a2828993935ad-Paper-Conference.pdf},
 volume = {36},
 year = {2023}
}

@article{Neugebauer1998,
author = {Neugebauer, M. and Forsyth, R. J. and Galvin, A. B. and Harvey, K. L. and Hoeksema, J. T. and Lazarus, A. J. and Lepping, R. P. and Linker, J. A. and Mikic, Z. and Steinberg, J. T. and von Steiger, R. and Wang, Y.-M. and Wimmer-Schweingruber, R. F.},
title = {Spatial structure of the solar wind and comparisons with solar data and models},
journal = {Journal of Geophysical Research: Space Physics},
volume = {103},
number = {A7},
pages = {14587-14599},
doi = {https://doi.org/10.1029/98JA00798},
url = {https://agupubs.onlinelibrary.wiley.com/doi/abs/10.1029/98JA00798},
eprint = {https://agupubs.onlinelibrary.wiley.com/doi/pdf/10.1029/98JA00798},
year = {1998}
}

@article{odstrcil2003modeling,
  title={Modeling 3-D solar wind structure},
  author={Odstrcil, D},
  journal={Advances in Space Research},
  volume={32},
  number={4},
  pages={497--506},
  year={2003},
  publisher={Elsevier}
}

@article{pawar_2021_pgml,
  title={Physics guided machine learning using simplified theories},
  author={Pawar, Suraj and San, Omer and Aksoylu, Burak and Rasheed, Adil and Kvamsdal, Trond},
  journal={Physics of Fluids},
  volume={33},
  number={1},
  year={2021},
  publisher={AIP Publishing}
}

@article{qin:2023:penn3,
  title={EMWP-RNN: A physics-encoded recurrent neural network for wave propagation in plasmas},
  author={Qin, Yilan and Fu, Haiyang and Xu, Feng and Jin, Yaqiu},
  journal={IEEE Antennas and Wireless Propagation Letters},
  volume={23},
  number={1},
  pages={219--223},
  year={2023},
  publisher={IEEE}
}

@INPROCEEDINGS{reza2025a,
  author={Mansouri, Reza and Kempton, Dustin J. and Riley, Pete and Angryk, Rafal A.},
  booktitle={2025 International Conference on Machine Learning and Applications (ICMLA)}, 
  title={Toward Data-Driven Surrogates of the Solar Wind with Spherical Fourier Neural Operator}, 
  year={2025},
  volume={},
  number={},
  pages={1070-1075},
  doi={10.1109/ICMLA66185.2025.00164}}

@INPROCEEDINGS{reza2025b,
  author={Mansouri, Reza and Kempton, Dustin J. and Riley, Pete and Angryk, Rafal A.},
  booktitle={2025 IEEE International Conference on Data Mining Workshops (ICDMW)}, 
  title={Autoregressive Surrogate Modeling of the Solar Wind with Spherical Fourier Neural Operator}, 
  year={2025},
  volume={},
  number={},
  pages={1-6},
  doi={10.1109/ICDMW69685.2025.00226}}

@article{reza2025dkist, 
title={Exploring Solar Granulation: from IMaX/SUNRISE to DKIST}, 
volume={38}, 
url={https://journals.flvc.org/FLAIRS/article/view/138987}, 
DOI={10.32473/flairs.38.1.138987}, 
number={1}, 
journal={The International FLAIRS Conference Proceedings}, 
author={Mansouri, Reza and Angryk, Rafal and Reardon, Kevin}, 
year={2025}, 
month={May}, 
}

@article{riley2021hux,
  title={Using a heliospheric upwinding extrapolation technique to magnetically connect different regions of the heliosphere},
  author={Riley, Pete and Issan, Opal},
  journal={Frontiers in Physics},
  volume={9},
  pages={679497},
  year={2021},
  publisher={Frontiers Media SA}
}

@article{riley2022hux,
  title={Theoretical refinements to the heliospheric upwind extrapolation technique and application to in-situ measurements},
  author={Issan, Opal and Riley, Pete},
  journal={Frontiers in Astronomy and Space Sciences},
  volume={8},
  pages={795323},
  year={2022},
  publisher={Frontiers Media SA}
}

@article{riley2001mas,
  title={An empirically-driven global MHD model of the solar corona and inner heliosphere},
  author={Riley, Pete and Linker, JA and Miki{\'c}, Z},
  journal={Journal of Geophysical Research: Space Physics},
  volume={106},
  number={A8},
  pages={15889--15901},
  year={2001},
  publisher={Wiley Online Library}
}

@article{raissi2019physics,
  title={Physics-informed neural networks: A deep learning framework for solving forward and inverse problems involving nonlinear partial differential equations},
  author={Raissi, Maziar and Perdikaris, Paris and Karniadakis, George E},
  journal={Journal of Computational physics},
  volume={378},
  pages={686--707},
  year={2019},
  publisher={Elsevier}
}

@misc{roy2025suryafoundationmodelheliophysics,
      title={Surya: Foundation Model for Heliophysics}, 
      author={Sujit Roy and Johannes Schmude and Rohit Lal and Vishal Gaur and Marcus Freitag and Julian Kuehnert and Theodore van Kessel and Dinesha V. Hegde and Andrés Muñoz-Jaramillo and Johannes Jakubik and Etienne Vos and Kshitiz Mandal and Ata Akbari Asanjan and Joao Lucas de Sousa Almeida and Amy Lin and Talwinder Singh and Kang Yang and Chetraj Pandey and Jinsu Hong and Berkay Aydin and Thorsten Kurth and Ryan McGranaghan and Spiridon Kasapis and Vishal Upendran and Shah Bahauddin and Daniel da Silva and Nikolai V. Pogorelov and Anne Spalding and Campbell Watson and Manil Maskey and Madhulika Guhathakurta and Juan Bernabe-Moreno and Rahul Ramachandran},
      year={2025},
      eprint={2508.14112},
      archivePrefix={arXiv},
      primaryClass={astro-ph.SR},
      url={https://arxiv.org/abs/2508.14112}, 
}

@misc{rao:2021:penn1,
      title={Hard Encoding of Physics for Learning Spatiotemporal Dynamics}, 
      author={Chengping Rao and Hao Sun and Yang Liu},
      year={2021},
      eprint={2105.00557},
      archivePrefix={arXiv},
      primaryClass={cs.LG},
      url={https://arxiv.org/abs/2105.00557}, 
}

@article{robinson:2022:pgml2,
  title={Physics guided neural networks for modelling of non-linear dynamics},
  author={Robinson, Haakon and Pawar, Suraj and Rasheed, Adil and San, Omer},
  journal={Neural Networks},
  volume={154},
  pages={333--345},
  year={2022},
  publisher={Elsevier}
}

@Inbook{Schwenn1990,
author="Schwenn, Rainer",
editor="Schwenn, Rainer
and Marsch, Eckart",
title="Large-Scale Structure of the Interplanetary Medium",
bookTitle="Physics of the Inner Heliosphere I: Large-Scale Phenomena",
year="1990",
publisher="Springer Berlin Heidelberg",
address="Berlin, Heidelberg",
pages="99--181",
isbn="978-3-642-75361-9",
doi="10.1007/978-3-642-75361-9_3",
url="https://doi.org/10.1007/978-3-642-75361-9_3"
}

@inproceedings{sener2018mtl,
author = {Sener, Ozan and Koltun, Vladlen},
title = {Multi-task learning as multi-objective optimization},
year = {2018},
publisher = {Curran Associates Inc.},
address = {Red Hook, NY, USA},
booktitle = {Proceedings of the 32nd International Conference on Neural Information Processing Systems},
pages = {525–536},
numpages = {12},
location = {Montr{\'e}al, Canada},
series = {NIPS'18}
}

@article{stepenyuk2026segmentation,
author = {Stepanyuk, Oleg and Kozarev, Kamen},
title = {Segmentation and Tracking of Eruptive Solar Phenomena With Convolutional Neural Networks},
journal = {Journal of Geophysical Research: Machine Learning and Computation},
volume = {3},
number = {1},
pages = {e2025JH000728},
doi = {https://doi.org/10.1029/2025JH000728},
url = {https://agupubs.onlinelibrary.wiley.com/doi/abs/10.1029/2025JH000728},
eprint = {https://agupubs.onlinelibrary.wiley.com/doi/pdf/10.1029/2025JH000728},
year = {2026}
}

@misc{shaier:pinn,
      title={Data-driven approaches for predicting spread of infectious diseases through DINNs: Disease Informed Neural Networks}, 
      author={Sagi Shaier and Maziar Raissi and Padmanabhan Seshaiyer},
      year={2022},
      eprint={2110.05445},
      archivePrefix={arXiv},
      primaryClass={cs.LG},
      url={https://arxiv.org/abs/2110.05445}, 
}

@inproceedings{vignesh2026localnostatereconstruction,
  title     = {Neural Operator based Multi-Field Reconstruction of Inner Solar Boundary State},
  author    = {Sathia, Vignesh Kumar Pandian and Mansouri, Reza and Kempton, Dustin J. and Riley, Pete and Angryk, Rafal A.},
  booktitle = {2026 International Conference on Machine Learning and Applications (ICMLA)},
  year      = {2026},
  note      = {Accepted; arXiv:2608.22782 [cs.LG]},
  url       = {https://arxiv.org/abs/2608.22782}
}

@article{xu2020solar,
  title={Solar image deconvolution by generative adversarial network},
  author={Xu, Long and Sun, Wen-Qing and Yan, Yi-Hua and Zhang, Wei-Qiang},
  journal={Research in Astronomy and Astrophysics},
  volume={20},
  number={11},
  pages={170},
  year={2020},
  publisher={National Astronomical Observatories, CAS and IOP Publishing Ltd.}
}

@ARTICLE{uiqi,
  author={Zhou Wang and Bovik, A.C.},
  journal={IEEE Signal Processing Letters}, 
  title={A universal image quality index}, 
  year={2002},
  volume={9},
  number={3},
  pages={81-84},
  doi={10.1109/97.995823}}

@Article{emv,
author={Rubner, Yossi
and Tomasi, Carlo
and Guibas, Leonidas J.},
title={The Earth Mover's Distance as a Metric for Image Retrieval},
journal={International Journal of Computer Vision},
year={2000},
month={Nov},
day={01},
volume={40},
number={2},
pages={99-121},
issn={1573-1405},
doi={10.1023/A:1026543900054},
url={https://doi.org/10.1023/A:1026543900054}
}

@article{nnse,
title = {River flow forecasting through conceptual models part I — A discussion of principles},
journal = {Journal of Hydrology},
volume = {10},
number = {3},
pages = {282-290},
year = {1970},
issn = {0022-1694},
doi = {https://doi.org/10.1016/0022-1694(70)90255-6},
url = {https://www.sciencedirect.com/science/article/pii/0022169470902556},
author = {J.E. Nash and J.V. Sutcliffe}
}

@inproceedings{yu2020pcgrad,
author = {Yu, Tianhe and Kumar, Saurabh and Gupta, Abhishek and Levine, Sergey and Hausman, Karol and Finn, Chelsea},
title = {Gradient surgery for multi-task learning},
year = {2020},
isbn = {9781713829546},
publisher = {Curran Associates Inc.},
address = {Red Hook, NY, USA},
booktitle = {Proceedings of the 34th International Conference on Neural Information Processing Systems},
articleno = {489},
numpages = {13},
location = {Vancouver, BC, Canada},
series = {NIPS '20}
}
